%% file: SCI.tex
\input{H}
\begin{document}


\sf 
\coloredtitle{The Electron Density from Selected Configuration Interaction}
\author{\color{CITECOL} Pavel Okun}
\affiliation{Department of Chemistry, University of Michigan, Ann Arbor, MI,  USA}
\author{\color{CITECOL} Paul M. Zimmerman}
\affiliation{Department of Chemistry, University of Michigan, Ann Arbor, MI,  USA}
\date{\today}
\begin{abstract}
Selected configuration interaction (SCI) methods closely approximate full configuration interaction (FCI) results at a fraction of the computational cost. While many SCI studies have assessed energy convergence to the FCI limit, similar analysis has not been performed for the density. This work examines density convergence with respect to the selection threshold of a well-known SCI algorithm, heat-bath CI. Numerical studies and an analytic expression relating perturbative wavefunction corrections to density convergence reveal the underlying structure of the SCI density and provide guidance on obtaining reliable densities in practice.
\end{abstract}

\input{H1}

\tableofcontents
\sec{Introduction}
Full configuration interaction (FCI) yields the exact solution to the electronic Schrödinger equation, but exponential scaling \cite{VMOG17} limits its scope to small systems. Selected configuration interaction (SCI) extends this reach by retaining only the most important terms in the CI expansion. While SCI is most often used to approximate the FCI energy, wavefunction properties are also accessible in principle. This work examines the electron density from SCI wavefunctions.

Unlike truncated CI expansions that restrict excitation levels \cite{SO96} (e.g., CIS, CISD), SCI allows all excitation levels but retains only important determinants. SCI is effective because most determinants contribute negligibly to the wavefunction \cite{IR01,HTU16}, while omitted contributions can be treated using perturbation theory (PT). The first SCI+PT method, configuration interaction using a perturbative selection made iteratively (CIPSI), dates to the 1970s \cite{BP74,EDM83,HMR73}. Advances in computer hardware \cite{FM20,SLUH25} and algorithms \cite{WTMJ23} have revived SCI over the last decade \cite{P21,ZE16,SE16,TFLH20,TLTH16,TLHH18,AM20,JGG21,CN21,LHTL20,S25,SGS24,ZGL25,ZLH20,ZZLZ25,SHLE18}. Despite its exponential scaling \cite{SHJA17,HTU16}, SCI achieves orders-of-magnitude speedups over FCI, enabling calculations on larger systems \cite{ZE16}.

SCI energy convergence follows a well-known linear rule \cite{CHOU18,LOHS18,HUS17,VTJL23,P21,HTU16,YU21,AM20,SMHS17,AB21,CN21,DSKP24,FTB21,LDAC24,MS18,ZLH20,YGLT20}, explained simply in Sec. \ref{sec:E}. However, a well-converged energy does not guarantee a well-converged wavefunction \cite{SO96,GS18}. For the ground states considered here, contractions of $|\Psi|^2$ \cite{M99,JD14,FNGD16,FND16,DM09,M10,M06,M04} contain the same information as $\Psi$ but are simpler to analyze. The simplest contraction, the electron density, is also the central quantity in density functional theory (DFT) \cite{HK64}.

FCI has at least three desirable properties: it is variational, size extensive, and systematically improvable \cite{SO96}. Where tractable, FCI yields more accurate results in larger basis sets, making it ideal for generating accurate training data \cite{C18} and explaining its renaissance in the age of machine learning. A promising CI-to-DFT pipeline makes SCI especially valuable: wavefunction densities are inverted to obtain exchange-correlation potentials for training density functionals \cite{TDKG23,KKHK25,RLZ24}. This motivates our analysis of the leading-order convergence of both the SCI energy and density.

\sec{SCI Review}
For $N$ electrons and $M$ nuclei, the Born-Oppenheimer electronic Hamiltonian \cite{SO96} is
\begin{equation}
\label{H}
\Ham = -\sum_{i = 1}^{N} \frac{\nabla_i^2}{2} - \sum_{i=1}^{M}\sum_{j = 1}^{N} \frac{Z_i}{|\bR_i - \br_j|} + \sum_{i < j}^{N}\frac{1}{|\br_i - \br_j|},
\end{equation}
where $\bR_i$ and $Z_i$ are the nuclear positions and charges, and $\br_i$ are the electron positions.  Atomic units ($\hbar$, the electron mass, and the proton charge are 1), with distances in Bohr radii and energies in Hartrees, are used throughout.  A central problem of quantum chemistry is solving the ground-state Schrödinger equation,
\begin{equation}
\label{GS}
\Ham\ket{\Psi} = \scr{E}\ket{\Psi},
\end{equation}
where $\ket{\Psi}$ and $\scr{E}$ are the exact wavefunction and energy. Beyond ground states, SCI applications include excited states \cite{SE17,TLTH16,CHOU18,HUS17,KP23,JGG21,AB21}, systems beyond the Born-Oppenheimer approximation \cite{B20,AB21,FB21}, vibrational structure \cite{TB23,BB21,FB21,LAB19}, relativistic systems \cite{MS18,WS23,SLUH25}, scattering \cite{DSKP24}, dynamics \cite{SE19}, linear response properties \cite{RKK26}, and nuclear gradients \cite{C23,P21b,UR25}. SCI has also been extended beyond Slater determinant expansions \cite{AM20,CN21}.

Equation (\ref{GS}) has $3N$ dimensions and no analytic solutions for $N>1$.  The standard approach \cite{SO96} transforms this differential equation into a linear algebra problem using Slater determinants constructed from molecular orbitals.  In our formalism and implementation, a restricted basis of $K$ spatial orbitals yields \cite{SO96,LHTL20} $N\Det$ determinants
\begin{equation}
\label{NDet}
N\Det = \binom{K}{N_\a}\binom{K}{N_\b},
\end{equation}
where $\a$ and $\b$ denote the two spin states, so $N = N_\a + N_\b$.  The determinants $\{\ket{n}\}$ can be indexed $n=1,\ldots,N\Det$, in the \textit{ideal order} (defined below). They are orthonormal, $\bra{m}\ket{n}=\d_{mn}$, and span a subspace of the full infinite-dimensional Hilbert space. The FCI Hamiltonian is the projection of the exact Hamiltonian, Eq. (\ref{H}), onto this subspace
\begin{equation}
\Ham\FCI = \sum_{ij = 1}^{N\Det} H_{ij} \ket{i}\bra{j}, \qquad H_{ij} = \mel{i}{\Ham}{j}.
\end{equation}
Its ground-state Schrödinger equation is
\begin{equation}
\Ham\FCI \ket{\Psi\FCI} = E\FCI\ket{\Psi\FCI}.
\end{equation}
$E\FCI$ and $\ket{\Psi\FCI}$ are the FCI ground-state energy and wavefunction. They are the best possible approximations to $\scr{E}$ and $\ket{\Psi}$ in the basis. The FCI wavefunction in the Slater determinant basis is
\begin{equation}
\ket{\Psi\FCI} = \sum_{n = 1}^{N\Det} C_n \ket{n}.
\end{equation}
The wavefunction is normalized: $\bra{\Psi\FCI}\ket{\Psi\FCI} = 1$.  FCI defines the \textit{ideal ordering}: the determinants are labeled so that $|C_n|>|C_{n+1}|$, i.e., increasing $n$ corresponds to decreasing importance. 

SCI algorithms partition the determinants $\{\ket{n}\}$ into two subsets: variational determinants $\{\ket{\mu}\}$ (labeled by Greek letters), with $\mu=1,\ldots,N\V$, and perturbative determinants $\{\ket{J}\}$ (capital letters), $J=1,\ldots,N\P$.  Thus $N\V+N\P=N\Det$.  The variational determinants define the SCI solution
\begin{multline}
\label{SCI}
\Ham\SCI = \sum_{\mu\nu = 1}^{N\V} H_{\mu\nu} \ket{\mu}\bra{\nu}, ~~ \ket{\Psi\SCI} = \sum_{\mu = 1}^{N\V} c_\mu \ket{\mu},\\
\Ham\SCI \ket{\Psi\SCI} = E\SCI\ket{\Psi\SCI}, ~~ \bra{\Psi\SCI}\ket{\Psi\SCI} = 1.
\end{multline}
We use $C$ ($c$) for FCI (SCI) coefficients, all of which are taken to be real.

While a perfect SCI would select determinants in \textit{ideal order}, determining this order requires an FCI calculation. CIPSI, adaptive CI (ACI) \cite{SE16,SE17}, and adaptive sampling CI (ASCI) \cite{P21,TLHH18,TLTH16,P23,P21b} estimate determinant importance using PT coefficients (Sec. \ref{sec:PT}). However, computing PT coefficients is expensive, motivating heat-bath CI (HBCI) \cite{HTU16,SHJA17}, which selects determinants faster but departs further from \textit{ideal order}.

HBCI starts from an initial variational subset containing at least the Hartree-Fock (HF) determinant.  At each iteration, determinants connected to the variational subset by single and double excitations are tested against the criterion
\begin{equation}
\label{HBTest}
|H_{t\mu}c_\mu| > \eps,
\end{equation}
where $\ket{t}$ is a trial determinant, $\ket{\mu}$ is a variational determinant, and $c_\mu$ is its coefficient in the HB wavefunction, Eq. (\ref{SCI}).  The positive parameter $\eps$, with units of energy, controls selection: larger values exclude more determinants, while $\eps=0$ recovers FCI.  A trial determinant $\ket{t}$ is added to the variational space if the inequality holds for any $\mu$.  Variations of this procedure include different exit conditions and semistochastic determinant sampling \cite{SHJA17}.  For further algorithmic details, see Ref. \cite{HTU16}.

HB may be faster than PT-based SCI methods because the test in Eq. (\ref{HBTest}) is cheaper than evaluating full PT quantities \cite{SHJA17,SE17,LOHS18,PCP23,SMHS17}. Although we employ HB, most sufficiently converged SCI methods are expected to yield similar variational spaces \cite{HTU16,HUS17,YU21}, so we do not emphasize algorithmic differences (see Refs. \cite{TFLH20,PCP23} for overviews and comparisons). We examine how SCI approaches FCI, rather than how either approaches the exact wavefunction. For comparisons of HB energies with experiment, see Ref. \cite{YGLT20}.

\ssec{Epstein-Nesbet Perturbation Theory}
\label{sec:PT}
Typically, SCI supplements the variational results in Eq. (\ref{SCI}) with PT \cite{EDM83,SE16} to account for leftover correlation. The FCI Hamiltonian is partitioned
\begin{equation}
\Ham\FCI = \Ham_0 + \scr{V},
\end{equation}
into an unperturbed Hamiltonian
\begin{equation}
\label{H0}
\Ham_0 = \Ham\SCI + \sum_{J = 1}^{N\P} H_{JJ}\ket{J}\bra{J},
\end{equation}
and a perturbation.  This partitioning is called Epstein-Nesbet (EN) PT.  For example, with 3 determinants $\{\ket{1},\ket{2},\ket{3}\}$ and variational subset $\{\ket{1},\ket{2}\}$, the perturbative determinant is $\ket{3}$.  The FCI Hamiltonian is
\begin{equation}
\Ham\FCI = \begin{pmatrix}
H_{11} & H_{12} & H_{13}\\
H_{21} & H_{22} & H_{23}\\
H_{31} & H_{32} & H_{33}\\
\end{pmatrix}.
\end{equation}
The EN partition is
\begin{equation}
\Ham_0 = \begin{pmatrix}
H_{11} & H_{12} & 0     \\
H_{21} & H_{22} & 0     \\
0      & 0      & H_{33}\\
\end{pmatrix}, ~
\scr{V} = \begin{pmatrix}
0      & 0      & H_{13}\\
0      & 0      & H_{23}\\
H_{31} & H_{32} & 0     \\
\end{pmatrix}.
\end{equation}
With this partitioning, textbook time-independent PT \cite{GS18,SO96} yields the FCI energy expansion to second order (PT2) and the wavefunction to first order
\begin{align}
\begin{split}
\label{PTexp}
\ket{\Psi\FCI} &= \ket{\Psi^{(0)}} + \ket{\D\Psi^{(1)}} + \mathcal{O}(2),\\ 
E\FCI          &= E^{(0)} + \D E^{(1)} + \D E^{(2)} + \mathcal{O}(3).\\
\end{split}
\end{align}
The zeroth-order result is SCI
\begin{equation}
\label{PT0}
\ket{\Psi^{(0)}} = \ket{\Psi\SCI}, \qquad E^{(0)} = E\SCI.
\end{equation}
The first-order energy correction vanishes: $\D E^{(1)}=\mel{\Psi\SCI}{\scr{V}}{\Psi\SCI}=0$.  The leading (second-order) correction is
\begin{equation}
\label{DE}
\D E = \sum_{J = 1}^{N\P}\frac{\left(\sum_{\mu = 1}^{N\V} H_{J\mu} c_\mu \right)^2}{E\SCI - H_{JJ}}.
\end{equation}
Hereafter, superscripts are omitted from leading corrections. Because the number of perturbative determinants can be large, HB uses an additional screening parameter \cite{SMHS17} $\eps\P$ ($0 < \eps\P < \eps$), implemented formally through the Heaviside step function
\begin{equation}
\D E \approx \sum_{J = 1}^{N\P}\frac{\left[\sum_{\mu = 1}^{N\V} H_{J\mu} c_\mu \Theta(|H_{J\mu} c_\mu| - \eps\P)\right]^2}{E\SCI - H_{JJ}}.
\end{equation}
Methods for sampling perturbative determinants are discussed in Refs. \cite{TLHH18,GSLC17,SHJA17}.

Using Eq. (\ref{SCI}) to evaluate the inner sum $\sum_{\mu = 1}^{N\V} H_{J\mu} c_\mu = \mel{J}{\Ham}{\Psi\SCI}$, Eq. (\ref{DE}) becomes
\begin{equation}
\label{dE}
\D E = \sum_{J = 1}^{N\P}\frac{\mel{J}{\Ham}{\Psi\SCI}^2}{E\SCI - H_{JJ}}.
\end{equation}
The leading wavefunction correction is first order
\begin{equation}
\label{PT1}
\ket{\D\Psi} = \sum_{J = 1}^{N\P} \frac{\mel{J}{\Ham}{\Psi\SCI}}{E\SCI - H_{JJ}} \ket{J}.
\end{equation}
This is orthogonal to the unperturbed wavefunction, $\bra{\Psi\SCI}\ket{\D\Psi} = 0$.  Since the SCI wavefunction is normalized, Eq. (\ref{SCI}), the first-order wavefunction $\ket{\Psi^{(1)}}  =  \ket{\Psi\SCI} + \ket{\D\Psi}$ is not
\begin{equation}
\bra{\Psi^{(1)}}\ket{\Psi^{(1)}} = 1 + \bra{\D\Psi}\ket{\D\Psi}.
\end{equation}
But $\bra{\D\Psi}\ket{\D\Psi}$ is second order, so $\ket{\Psi^{(1)}}$ is normalized to first order.

\sec{Computational Details}
Atoms and molecules with 10 or fewer electrons were examined in 3 Gaussian basis sets: cc-pVDZ (2Z), cc-pVTZ (3Z), and cc-pVQZ (4Z) \cite{D89}. Molecular geometries are in Table \ref{tab:G}. $L_1$ metrics were computed on a Becke-partitioned real-space grid formed from a product of 50 radial and 1202 angular points centered at each atom. For LiH and \BeH2, the number of grid points was increased to keep the normalization error below $10^{-5}$.

HB computations were performed in a natural orbital basis \cite{TSKL25,SO96}, formed from the density matrix of a preliminary CI wavefunction.  Each Hamiltonian was diagonalized with the Davidson algorithm \cite{D75}, using integrals calculated with the SlaterGPU library \cite{DWZ22} and the resolution-of-the-identity approximation for two-electron repulsion integrals \cite{WHPA98}.  For all calculations, $\eps\P = 10^{-7}$.

The FCI energy was estimated using a benchmark $\eps = \eps\Ben$, with $\eps\Ben \leq 10^{-5}$. Whenever affordable, we took $\eps\Ben=10^{-6}$.  Benchmark values are listed in Tables \ref{tab:Fit} and \ref{tab:FitSI}.

\sec{Energy Convergence}
\label{sec:E}
The residual correlation energy (the SCI error relative to FCI) is
\begin{equation}
E_{\sss{R}} = E\SCI - E\FCI.
\end{equation}
The variational principle gives $E\FCI < E\SCI \implies E_{\sss{R}} > 0$. For a well-converged SCI wavefunction, the sum of SCI and PT energies is close to FCI. Table \ref{tab:Ec} confirms this, showing $E_{\sss{R}}$ at $\eps = 10^{-3}$ and the fraction recovered by $\D E$. Additional examples appear in Table \ref{tab:EcSI} of the supplemental information (SI). This suggests that the FCI--SCI overlap $\Om = |\bra{\Psi\SCI}\ket{\Psi\FCI}|$ is close to 1, i.e., the perturbation is small.
\begin{table}
$\begin{array}{|c|c|l|l|l|l|l|l|}
\hline
\mc{2}{|c|}{} & \mc{3}{c|}{E_{\sss{R}}} & \mc{3}{c|}{-\D E/E_{\sss{R}}}\\
\hline
\text{System} & N & \mc{1}{c|}{\text{2Z}} & \mc{1}{c|}{\text{3Z}} & \mc{1}{c|}{\text{4Z}} & \text{2Z} & \text{3Z} & \text{4Z} \\
\hline
\text{Be}    &  4 & 0.015 & 0.097 & 0.18 & 1.000 & 1.010 & 1.044 \\
\text{Ne}    & 10 & 12    & 8.5   & 11   & 1.003 & 1.043 & 1.096 \\
\text{\Be2}  &  8 & 1.3   & 2.9   & 4.9  & 1.003 & 0.991 & 0.980 \\
\text{FH}    & 10 & 2.6   & 7.6   & 11   & 1.058 & 1.084 & 1.129 \\
\text{\BeH2} &  6 & 0.26  & 1.0   & 1.5  & 0.97  & 0.94  & 1.00  \\
\text{\H2O}  & 10 & 3.9   & 9.1   & 12   & 1.05  & 1.09  & 1.13  \\
\hline
\end{array}$
\caption{Residual correlation energies (milliHartrees) for selected systems at $\eps=10^{-3}$ and the fraction recovered by $\D E$.}
\label{tab:Ec}
\end{table}

Plots of SCI energy against $\D E$ are nearly linear, with the best-fit y-intercept closely approximating the FCI energy. This well-known extrapolation procedure \cite{CHOU18,LOHS18,HUS17,VTJL23,P21,TLHH18,YU21,AM20,SMHS17,AB21,CN21,DSKP24,FTB21,LDAC24,MS18,BL24} is usually employed empirically. Here, we derive it using ENPT. Reference \cite{BL24} offers a different perspective.

\begin{figure}[!htb]
\includegraphics[width=0.9\columnwidth]{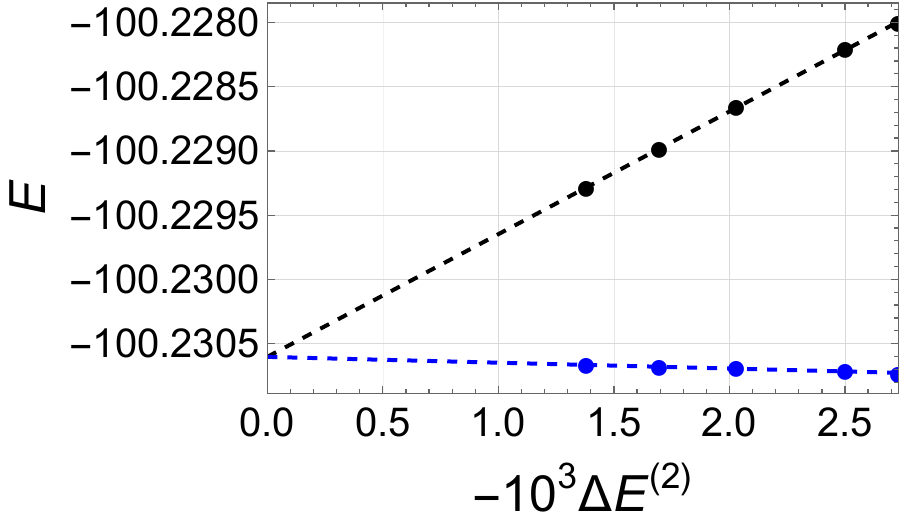}
\caption{The 2Z FH SCI (black) and PT2 (blue) energies with dashed best-fit lines.  The extrapolated FCI energy is -100.23060, differing from the true result by $2\times10^{-5}$.  We scaled the $x$-axis to improve aesthetics.}
\label{fig:E}
\end{figure}

For 2Z FH in Fig. \ref{fig:E}, the unscaled best-fit line for the SCI energy is
\begin{equation}
\label{SCIFit}
E\SCI = 0.95461 (-\D E) - 100.23060.
\end{equation} 
The unscaled PT2 best-fit line is
\begin{equation}
\label{PTFit}
E^{(2)} = (0.95461 - 1) (-\D E) - 100.23060.
\end{equation}
The two lines share a $y$-intercept and their slopes differ by 1, both features holding to many decimal places for every system examined. The high SCI $R^2$ (0.999904) is typical \cite{P21}, as are the SCI and PT2 slopes being close to 1 and 0, respectively.

Assuming the second-order ENPT expansion in Eq. (\ref{PTexp}) is exact, with no higher-order corrections,
\begin{equation}
E\FCI = E\SCI + \D E.
\end{equation}
This yields
\begin{equation}
\label{EMod}
E\SCI = x + E\FCI, \qquad x = -\D E.
\end{equation}
The variational principle implies $-\D E \geq 0$, so this is a line with slope 1. If the PT2 energy were exact, $E^{(2)}=E\FCI$, its plot against $x$ would have slope 0, and both would have $R^2=1$. Higher-order corrections explain why the slope and $R^2$ in Eq. (\ref{SCIFit}) differ from 1 and why the PT2 slope is not exactly 0.

The extrapolation rule is thus an indirect application of second-order PT. Extrapolation is unnecessary for the small systems examined here because the PT corrections are small, but useful for larger systems \cite{CHOU18}. Even for small systems, the rule provides a test of ENPT: if ENPT works well, so will linear extrapolation. This also explains its success for vibrational SCI \cite{FB21}. The rule works whenever the leading PT correction accounts for most of the error, whether for a chemical system, harmonic oscillator, or relativistic quantum field.

The SCI--FCI overlap $\Om$ increases monotonically as the SCI best-fit slope and $R^2$ approach 1. A numerical (perhaps analytic) relationship between $\Om$ and either quantity may be found. PT may become convergent above a threshold $\Om$, which seems plausible since the FCI Hilbert space is finite. Estimating this threshold could reduce the cost of SCI diagonalization, with higher-order PT recovering the remaining correlation. Although considered since the earliest days of SCI \cite{EDM83}, higher-than-second-order PT remains underexplored. We leave this speculation for future work and turn to our main topic: the density.

\sec{Density Convergence}
\label{sec:Den}
In the notation of Ref. \cite{SO96}, the electronic density is related to the $N$-electron wavefunction by
\begin{equation}
\label{Den}
\r(\br) = N \int d\om\,d\bx_2...d\bx_N\, |\Psi(\om,\br,\bx_2,...,\bx_N)|^2,
\end{equation}
where $\bx = (\om,\br)$ comprises spin ($\om$) and spatial ($\br$) coordinates. We measure convergence with the $L_1$ error
\begin{equation}
\label{L1}
L_1(\eps) = \int d\br\, |\r(\eps,\br) - \r\FCI(\br)|,
\end{equation}
where $\r(\eps,\br)$ is the HB density at $\eps$. HB recovers the FCI density at $\eps=0$, $\r(0,\br)=\r\FCI(\br)$, but this calculation is usually unaffordable. We therefore approximate the true $L_1$ using the benchmark $\eps\Ben$:
\begin{equation}
\label{L1Ben}
L_1^{\sss{B}}(\eps) = \int d\br\, |\r(\eps,\br) - \r(\eps\Ben,\br)|.
\end{equation}
This approximation breaks down when
\begin{equation}
\label{Break}
\eps\sim\eps\Ben \implies L_1^{\sss{B}}(\eps) \sim L_1(\eps\Ben),
\end{equation}
i.e., when the HB error relative to the benchmark becomes comparable to the error of the benchmark density itself.  Hereafter, the superscript B is omitted, and context distinguishes the exact and benchmark $L_1$.

For the same systems examined above, the $L_1$ values from Eq. (\ref{L1Ben}) over a range of $\eps$ are well described by
\begin{equation}
\label{L1Power}
L_1 = B \eps^A, \qquad A > 0.
\end{equation}
We linearize this:
\begin{equation}
\label{L1Lin}
-\log_{10}L_1 = -A\log_{10}\eps  - \log_{10}B.
\end{equation}
$A$ and $B$ depend on the basis set, system, and particulars of the HB algorithm, and the relation is expected to hold for sufficiently small $\eps$.  $A$ determines the SCI convergence rate and is listed for selected systems in Table \ref{tab:A} and for all systems in Table \ref{tab:ASI} of the SI.
\begin{table}
$\begin{array}{|c|c|c|c|}
\hline
\text{System} & \text{2Z} & \text{3Z} & \text{4Z} \\
\hline
\text{Be}    & 0.502 & 1.244 & 1.219 \\
\text{Ne}    & 1.718 & 1.075 & 1.014 \\
\text{\Be2}  & 1.224 & 0.995 & 0.855 \\
\text{FH}    & 1.362 & 1.043 & 1.009 \\
\text{\BeH2} & 1.334 & 1.170 & 1.077 \\
\text{\H2O}  & 1.212 & 0.972 & 0.910 \\
\hline
\end{array}$
\caption{$A$ from fitting Eq. (\ref{L1Lin}) to $L_1$ data.}
\label{tab:A}
\end{table}

Tables \ref{tab:Fit} and \ref{tab:FitSI} list $\eps\Ben$, the total determinant count ($N\Det$), the determinant count in $\r(\eps\Ben,\br)$ ($N\Ben$), and $R^2$ for fitting Eq. (\ref{L1Lin}). Generally, larger $N\Det$ yields $R^2$ values closer to 1. An IR (low-energy) cutoff is introduced above $\eps\Ben$ because the fit breaks down as $\eps$ approaches $\eps\Ben$. Similarly, a UV (high-energy) cutoff is used at large $\eps$ because $\ket{\Psi\SCI}$ poorly approximates $\ket{\Psi\FCI}$. Both cutoffs are listed in Table \ref{tab:CUT} of the SI. This strategy gives the leading-order behavior of the fit.
\begin{table*}
$\begin{array}{|c|c|c|c|c|c|c|l|c|c|c|l|c|c|}
\hline
\mc{2}{|c|}{} & \mc{4}{c|}{\text{2Z}} & \mc{4}{c|}{\text{3Z}} & \mc{4}{c|}{\text{4Z}}\\
\hline
\text{System} & N & R^2 & N\Det & N\Ben & 10^6\eps\Ben & R^2 & \mc{1}{c|}{N\Det} & N\Ben & 10^6\eps\Ben & R^2 & \mc{1}{c|}{N\Det} & N\Ben & 10^6\eps\Ben \\
\hline
\text{Be}    &  4 & 0.957 & 8.3\x10^3 & 3.3\x10^3 & 1 & 0.961 & 1.9\x10^5    & 3.9\x10^4 & 1 & 0.939 & 2.2\x10^6    & 1.0\x10^5 & 1 \\
\text{Ne}    & 10 & 0.978 & 4.0\x10^6 & 6.9\x10^5 & 1 & 0.966 & 2.0\x10^{10} & 4.1\x10^7 & 1 & 0.936 & 1.2\x10^{13} & 8.6\x10^7 & 3 \\
\text{\Be2}  &  8 & 0.998 & 4.2\x10^8 & 1.2\x10^6 & 1 & 0.986 & 2.4\x10^{11} & 1.7\x10^7 & 1 & 0.979 & 3.3\x10^{13} & 6.0\x10^7 & 1 \\
\text{FH}    & 10 & 0.997 & 1.4\x10^8 & 3.6\x10^6 & 1 & 0.996 & 1.2\x10^{12} & 6.3\x10^7 & 2 & 0.998 & 1.1\x10^{15} & 8.2\x10^7 & 6 \\
\text{\BeH2} &  6 & 0.997 & 4.1\x10^6 & 2.5\x10^5 & 1 & 0.998 & 9.5\x10^8    & 3.8\x10^6 & 1 & 0.986 & 6.1\x10^{10} & 1.5\x10^7 & 1 \\
\text{\H2O}  & 10 & 0.999 & 1.8\x10^9 & 8.6\x10^6 & 1 & 0.998 & 2.1\x10^{13} & 8.9\x10^7 & 2 & 0.999 & 2.4\x10^{16} & 8.8\x10^7 & 7 \\
\hline
\end{array}$
\caption{Benchmark $\eps$, total and benchmark determinant counts, and $R^2$ values for selected systems.}
\label{tab:Fit}
\end{table*}

Equation (\ref{L1Power}) is specific to HBCI through $\eps$. In the next section, we relate density convergence to the perturbative correction to obtain a more general expression.

\sec{Analytic Density Convergence}
\label{sec:L1PT}
First-order ENPT yields (Appendix \ref{sec:DenDer}) another approximation:
\begin{equation}
\label{L1PT}
L_1 \sim N \sum_{J = 1}^{N\P} \left(\frac{\mel{J}{\Ham}{\Psi\SCI}}{E\SCI - H_{JJ}}\right)^2.
\end{equation}
We call this the analytic $L_1$ and Eq. (\ref{L1Power}) the empirical $L_1$. Although the empirical formula does not follow obviously from the analytic one, both agree to leading order. The analytic formula relies on three assumptions (Appendix \ref{sec:DenDer}): a closed-shell wavefunction, small molecular orbital overlap, and the validity of ENPT. Unlike the empirical formula, it applies to all SCI algorithms when $\Om$ is sufficiently high.

\begin{figure}[!htb]
\includegraphics[width=0.9\columnwidth]{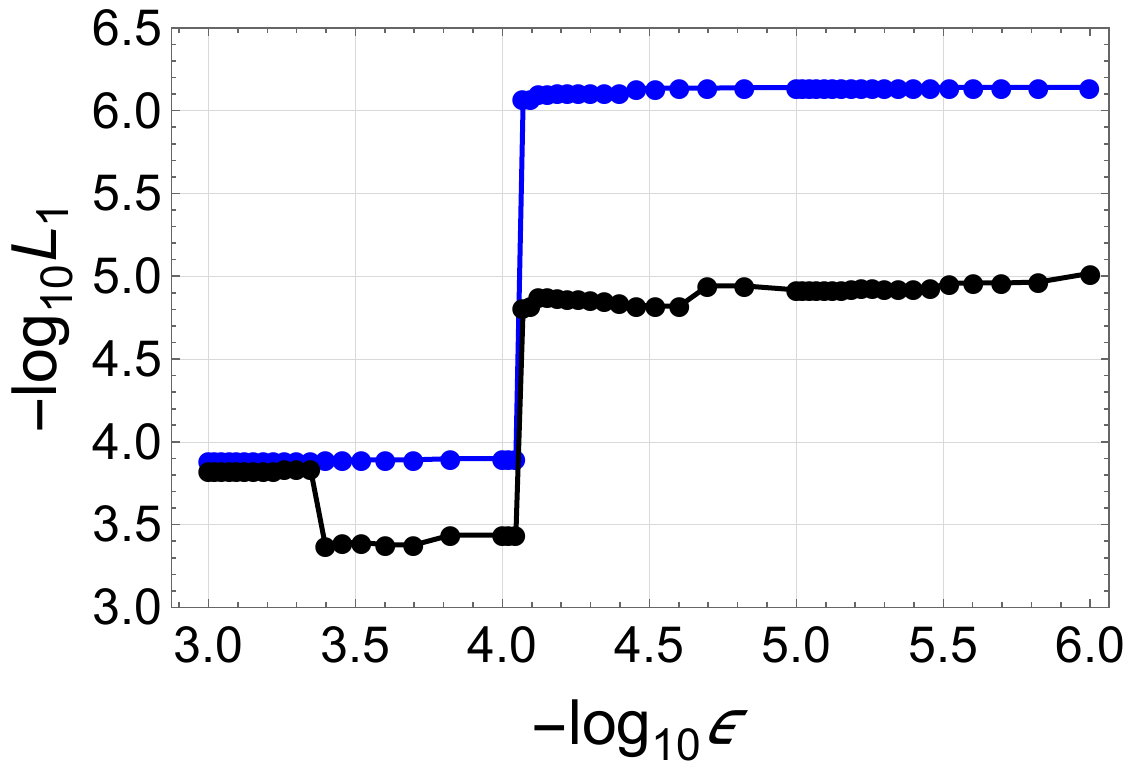}
\caption{$L_1$ errors (black) for 3Z Li and their PT approximations from Eq. (\ref{L1PT}) (blue).  This system is small enough to use FCI as the benchmark.}
\label{fig:Li}
\end{figure}

Equation (\ref{L1Power}) fails for small systems (small $N\Det$), such as 3Z Li (Fig. \ref{fig:Li}), where we observe a step function rather than a line. For small $N\Det$, small changes in $\eps$ introduce few new determinants, barely changing the density. Although linearity breaks down, the analytic formula in Eq. (\ref{L1PT}) still captures the step-function behavior, including the large jump near $\eps=10^{-4}$. However, the analytic curve appears to have a constant offset, possibly because Eq. (\ref{L1PT}) was derived for closed-shell systems, whereas Li is open shell. All other plotted systems are closed shell.

\begin{figure}[!htb]
\includegraphics[width=0.9\columnwidth]{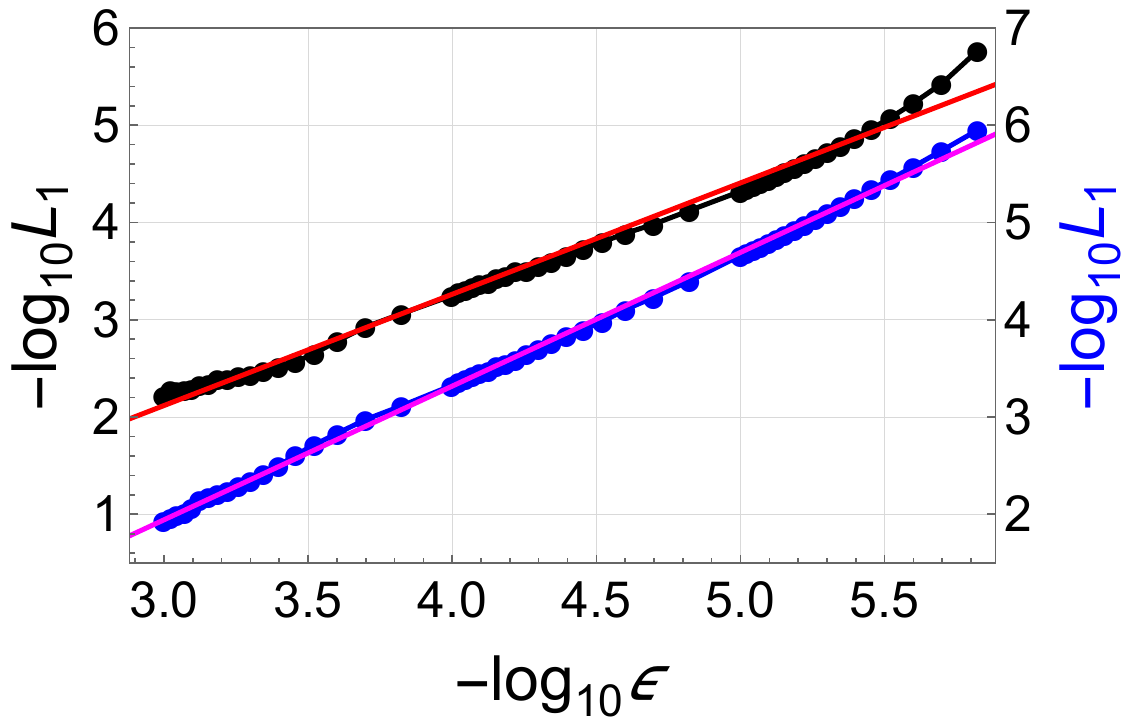}
\includegraphics[width=0.9\columnwidth]{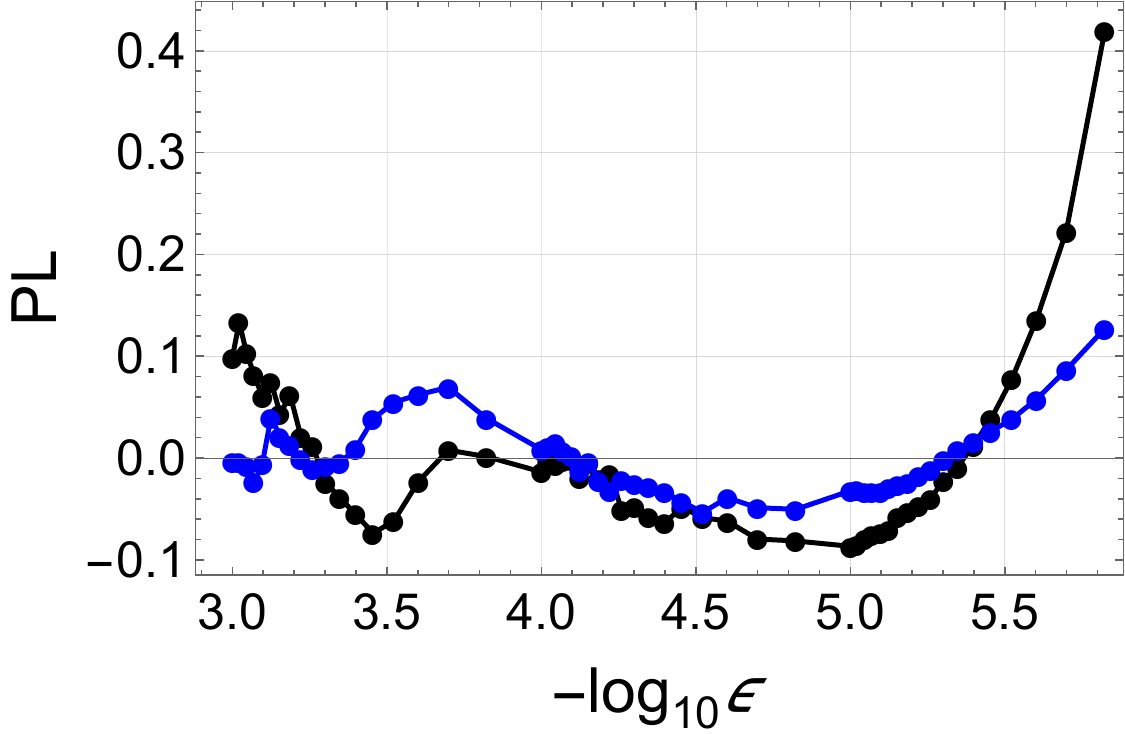}
\caption{Top: The exact $L_1$ values (black) and their Eq. (\ref{L1PT}) approximations (blue) with best-fit lines for 2Z \H2O.  The blue curve uses the right $y$-axis, shifted down one unit to avoid overlap.  Bottom: Same curves with best-fit lines subtracted.}
\label{fig:2ZH2O}
\end{figure}

All other systems plotted are large enough to exhibit linearity. To simplify the analysis, we omitted UV/IR cutoffs and used the same $\eps$ values ($10^{-3}$ to $10^{-6}$) throughout this section and Appendix \ref{sec:Fig}. For a typical system, 2Z \H2O, Fig. \ref{fig:2ZH2O} (top panel) shows the $L_1$ values (black), their PT approximations (blue), and best-fit lines. Both datasets are linear, confirming that Eq. (\ref{L1Lin}) captures the leading behavior and Eq. (\ref{L1PT}) provides a good approximation. The bottom panel reveals post-linear (PL) corrections by subtracting the best-fit lines. The striking similarity of the resulting curves shows that Eq. (\ref{L1PT}) also captures these corrections. Equation (\ref{L1PT}) breaks down at large $\eps$ as $\Om$ decreases and ENPT fails, but remains valid as $\eps\rightarrow0$, where the ``exact'' $L_1$ values break down due to benchmark errors, Eq. (\ref{Break}). For 2Z \BeH2, where the FCI density was directly computable without a benchmark, linearity persists as $\eps \ra 0$.

\begin{figure}[!htb]
\includegraphics[width=0.9\columnwidth]{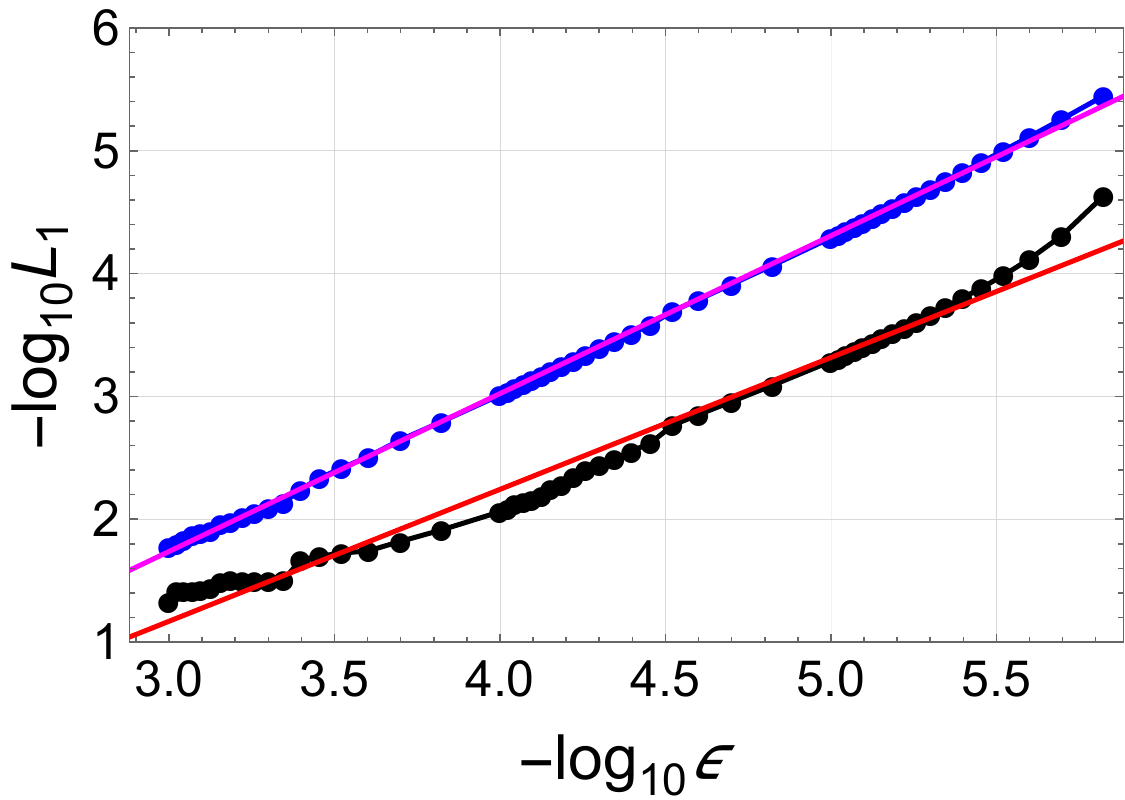}
\includegraphics[width=0.9\columnwidth]{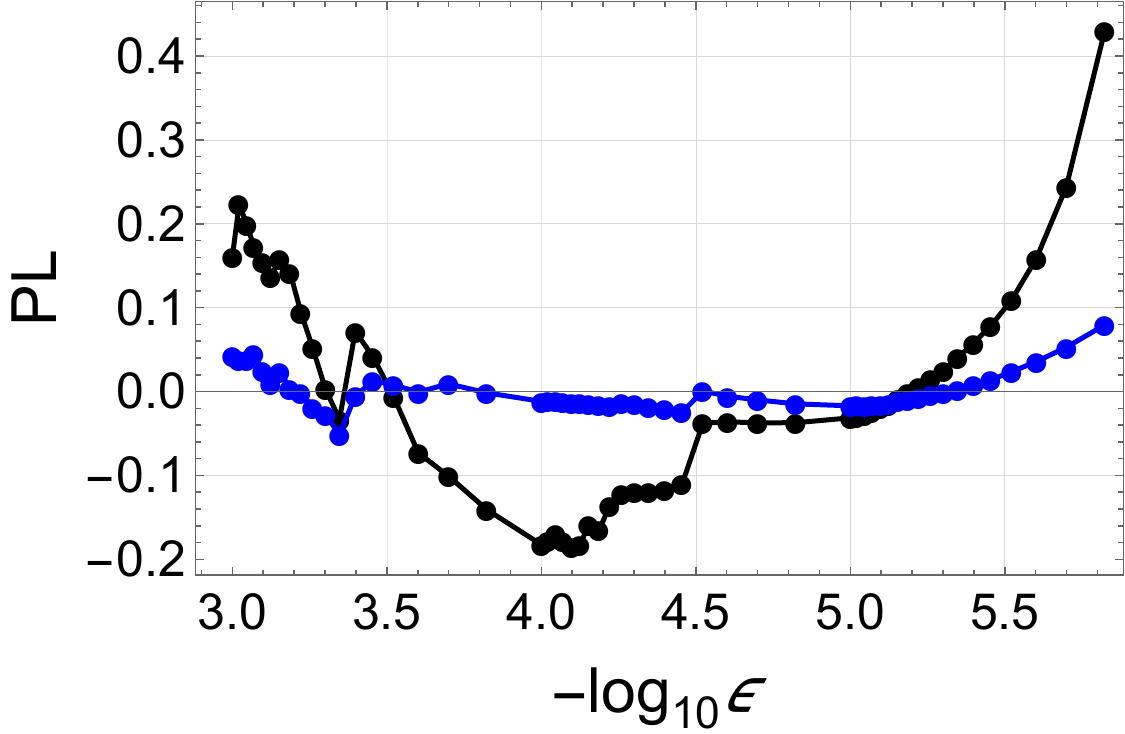}
\caption{Same as Fig. \ref{fig:2ZH2O}, but for 3Z \CH2 and with no offset.}
\label{fig:3ZCH2}
\end{figure}

Most systems examined behaved like 2Z \H2O. Sometimes, however, the analytic $L_1$ curve is highly linear but reproduces the PL corrections less accurately because subtracting the best-fit line leaves a curve close to 0. For example, in 3Z \CH2 (Fig. \ref{fig:3ZCH2}), the analytic curve captures some PL behavior but misses the large dip near $\eps=10^{-4}$.

Additional plots appear in Appendix \ref{sec:Fig}. Table \ref{tab:L1} summarizes the slopes and $R^2$ values of the best-fit lines for all exact and analytic $L_1$ data plotted in this paper (excluding Li). The analytic $R^2$ always exceeds that obtained by fitting the empirical Eq. (\ref{L1Lin}) to the exact data.
\begin{table}
\begin{tabular}{|c|c|c|c|c|c|}
\hline
\mc{2}{|c|}{} & \mc{2}{c|}{Slope} & \mc{2}{c|}{$R^2$}\\
\hline
System & Basis & Exact & PT1 & Exact & PT1 \\
\hline
\mr{3}{*}{Ne}    & 2Z & 1.659 & 1.815 & 0.944 & 0.969 \\
                 & 3Z & 1.241 & 1.447 & 0.986 & 0.997 \\
                 & 4Z & 1.113 & 1.309 & 0.989 & 0.998 \\
\hline
\mr{2}{*}{FH}    & 2Z & 1.322 & 1.478 & 0.994 & 0.997 \\
                 & 3Z & 0.999 & 1.221 & 0.993 & 0.999 \\
\hline
sFH              & 2Z & 1.341 & 1.500 & 0.989 & 0.994 \\
\hline
\mr{3}{*}{\BeH2} & 2Z & 1.280 & 1.614 & 0.991 & 0.999 \\
                 & 3Z & 1.215 & 1.406 & 0.993 & 0.999 \\
                 & 4Z & 1.133 & 1.306 & 0.990 & 0.999 \\
\hline
\mr{2}{*}{\CH2}  & 2Z & 1.378 & 1.549 & 0.989 & 0.999 \\
                 & 3Z & 1.074 & 1.285 & 0.980 & 1.000 \\
\hline
\H2O             & 2Z & 1.144 & 1.375 & 0.992 & 0.999 \\
\hline
\end{tabular}
\caption{Exact and analytic $L_1$ slopes and $R^2$ values; sFH denotes stretched FH (Table \ref{tab:G}).}
\label{tab:L1}
\end{table}

\sec{Conclusion}
We used ENPT to explain the well-known energy extrapolation rule and leading-order density convergence, deriving Eq. (\ref{L1PT}), which approximates the true $L_1$ without requiring a benchmark, unlike empirical formulas such as Eq. (\ref{L1Power}). Rather than computing the FCI density or an expensive approximation, cheap SCI calculations can generate a log plot of the $L_1$ error using Eq. (\ref{L1PT}). If the plot is linear, ENPT is working ($\Om$ is close to 1), allowing us to estimate the SCI accuracy and convergence rate. This estimate gives the $\eps$ (and computational cost) needed to reach a desired accuracy. For perspective, an $L_1$ error of $10^{-4}$ per electron is excellent \cite{KKHK25} for generating exchange-correlation potential training sets. This linearity can also provide a numerical estimate of $\Om$, supplementing the estimate from the energy (Sec. \ref{sec:E}).

Future work will examine higher-order ENPT corrections to energy and density, particularly whether and where the PT expansion converges. The finite Hilbert space may permit tight quantitative convergence bounds. Such bounds could optimize SCI calculations by minimizing the variational subspace and recovering the remaining correlation with PT, since diagonalizing $\Ham\SCI$ is the most expensive step \cite{D75,C22}.

\sec{Acknowledgments}
We thank the U.S. Department of Energy (grant DE-SC0022241) for funding and the National Energy Research Scientific Computing Center (NERSC), a U.S. Department of Energy Office of Science User Facility, for computational resources on the Perlmutter supercomputer (grants BES-ERCAP0034270 and BES-ERCAP0037081).

\bibliography{BIB}

\appendix
\input{Figs}
\input{Tab}
\input{DenDer}
\end{document}

%% file: H.tex
\documentclass[twocolumn,floatfix,amssymb,amsmath,secnumarabic,nofootinbib, nobalancelastpage,longbibliography]{revtex4-2}    

\usepackage[pdftex]{graphicx} 
\usepackage{dcolumn}  
\usepackage{bm}       
\usepackage[usenames,dvipsnames]{color}														
\definecolor{URLCOL}{rgb}{0,0.52,0.83} 
\definecolor{LINKCOL}{rgb}{0.05,0.5,0} 
\definecolor{CITECOL}{rgb}{0.25,0,0.48} 
\usepackage{epstopdf}
\usepackage[pdftex,bookmarks,breaklinks,bookmarksopen,bookmarksnumbered,colorlinks,linkcolor=LINKCOL,linktocpage,citecolor=CITECOL,urlcolor=URLCOL,pdfpagemode=UseOutline,pdftex]{hyperref}
\usepackage{datetime}

\def\preprintlink{ \href{http://dft.uci.edu + PAPER REF}{title of paper} }
\def\preprinttext{~}

\usepackage{fancyhdr}
\makeatletter
\fancypagestyle{titlepage}
{
	\lhead{\textsc{\preprinttext\ ~ \href{http://dft.uci.edu/publications.php}{~}}}
	\chead{}
	\rhead{\preprintlink}
	\lfoot{}
}
\makeatother
\def\preprintlink{ 
	\href{http://dft.uci.edu}
        {
~}
	}

\usepackage{graphicx}
\usepackage{amsmath}
\usepackage{cancel} 
\usepackage{physics} 
\usepackage{mathrsfs} 
\usepackage{subfigure} 
\usepackage{dcolumn} 
\usepackage{tabularx}
\usepackage{mathtools}
\usepackage{units}
\usepackage{bm}
\usepackage{threeparttable}
\usepackage[normalem]{ulem}
\usepackage{array,multirow}
\usepackage{appendix}
\usepackage{epstopdf}
\usepackage{booktabs}
\usepackage{natbib}
\usepackage{feynmp}
\usepackage{threeparttable}
\usepackage{CJKutf8}

\definecolor{TITLECOL}{rgb}{0.1,0.2,0.7} 
\definecolor{PCOL}{rgb}{0.5,0.06,0.01} 
\definecolor{CHAPCOL}{rgb}{0,0.48,0} 
\definecolor{SECOL}{rgb}{0.1,0.2,0.7} 
\definecolor{CONTENTSCOL}{rgb}{0.1,0.2,0.7} 
\definecolor{SSECOL}{rgb}{0.25,0,0.48} 
\definecolor{SSSECOL}{rgb}{0.2,0.08,0.53} 
\definecolor{SHDCOL}{rgb}{0.4,0,0} 
\definecolor{ITMCOL}{rgb}{0.4,0,0} 
\definecolor{EXCOL}{rgb}{0,0.47,0.01} 
\definecolor{DEFCOL}{rgb}{0,0.42,0.01} 

\def\coloredtitle#1{\title{\textcolor{TITLECOL}{#1}}} 

\definecolor{URLCOL}{rgb}{0,0.17,0.43} 
\definecolor{LINKCOL}{rgb}{0.05,0.4,0} 
\definecolor{CITECOL}{rgb}{0.35,0,0.48} 

\definecolor{ngreen}{rgb}{0,0.48,0}

\def\sec#1{\section{\textcolor{SECOL}{#1}}}
\def\ssec#1{\subsection{\textcolor{SSECOL}{#1}}}

\def\sectable#1{
\addcontentsline{toc}{subsection}{~~Table: \textcolor{SSECOL}{#1}}
\begin{table*}[h]
\caption{\bf \textcolor{SSECOL}{#1}}
}

\def\bea{\begin{eqnarray}}
\def\eea{\end{eqnarray}}
\def\ben{\begin{equation}}
\def\een{\end{equation}}
\def\benu{\begin{enumerate}}
\def\enu{\end{enumerate}}

\def\bei{\begin{itemize}}
\def\eei{\end{itemize}}
\def\beit{\begin{itemize}}
\def\eit{\end{itemize}}
\def\benu{\begin{enumerate}}
\def\enu{\end{enumerate}}

\def\sss{\scriptscriptstyle\rm}

\def\g{_\gamma}

\def\l{^\lambda}

\def\1var{(\bx_1...\bx)}

\def\br{{\bf r}}
\def\bR{{\bf R}}

\def\bx{{\bf x}}

\def\bj{{\bf j}}

\def\x{_{\sss X}}

\def\H{_{\sss H}}
\def\Det{_{\sss{D}}} 
\def\V{_{\sss{V}}} 
\def\P{_{\sss{P}}} 
\def\Ben{_{\sss{B}}} 

\def\FCI{^{\rm FCI}}
\def\SCI{^{\rm SCI}}

\def\sph_int{ {\int d^3 r}}

\definecolor{SPECOL}{rgb}{0,0.47,0.01}
\definecolor{QUOCOL}{rgb}{0,0,0.2}
\definecolor{SHDCOLb}{rgb}{0.69,0.4,0.1}

\definecolor{SPEQ}{rgb}{0.01,0.4,0.05} %

\definecolor{SPEQv}{rgb}{0.45,0.05,0.45} %

\definecolor{SPEQb}{rgb}{0.01,0.1,0.65} %

\definecolor{SPEQr}{rgb}{0.57,0.05,0.1} %

\def\sec#1{\section{\textcolor{SECOL}{#1}}}
\def\ssec#1{\subsection{\textcolor{SSECOL}{#1}}}

\def\bay{\begin{array}}
\def\eay{\end{array}}
\def\bit{\begin{itemize}}
\def\beit{\begin{itemize}}
\def\eit{\end{itemize}}

\def\floor{\text{floor} }

\def\dd{~ \rotatebox{320}{\hspace{-5pt}\vbox to 5 pt {\hspace{-5pt} \hbox to 5pt {$\cdots$}}}\!\! }
\def\th{$\frac{1}{3}$}

\def\Li2{Li\textsubscript{2}} 
\def\Be2{Be\textsubscript{2}} 
\def\B2{B\textsubscript{2}} 
\def\OH+{OH\textsuperscript{+}} 
\def\NH2+{NH$_2^+$} 
\def\BeH2{BeH\textsubscript{2}} 
\newcommand{\CH}[1]{CH\textsubscript{#1}} 
\def\BH3{BH\textsubscript{3}} 
\def\H2O{H\textsubscript{2}O} 

%% file: H1.tex

\maketitle
\def\floor#1{{\lfloor}#1{\rfloor}}
\def\sm#1{{\langle}#1{\rangle}}
\def\dis{_{disc}}
\newcommand{\Z}{\mathbb{Z}}
\newcommand{\R}{\mathbb{R}}
\def\w{^{(0)}}
\def\w{^{\rm WKB}}
\def\II{^{\rm II}}
\def\hd#1{\noindent{\bf\textcolor{red} {#1:}}}
\def\hb#1{\noindent{\bf\textcolor{blue} {#1:}}}
\def\eps{\epsilon}
\def\ew{\epsilon\w}
\def\ej{\epsilon_j}
\def\upet{^{(\eta)}}
\def\ejeta{\ej\upet}
\def\tjeta{\tj\upet}
\def\bej{{\bar \epsilon}_j}
\def\ewj{\epsilon\w_j}
\def\tj{t_j}
\def\vj{v_j}
\def\F{_{\sss F}}
\def\xt{x_{\sss T}}
\def\sc{^{\rm sc}}
\def\al{\alpha}
\def\ae{\al_e}
\def\bj{\bar j}
\def\bz{\bar\zeta}
\def\eq#1{Eq.\, (\ref{#1})}
\def\cN{{\cal N}}

\graphicspath{{./F/}}
\def\b{\beta}
\def\Lam{\Lambda}
\def\lam{\lambda}
\def\G{\Gamma}
\def\g{\gamma}
\def\eps{\epsilon}
\def\om{\omega}
\def\Om{\Omega}
\def\D{\Delta}
\def\d{\delta}
\def\r{\rho}
\def\a{\alpha}
\def\th{\theta}
\def\TH{\Theta}
\def\z{\zeta}
\def\sig{\sigma}
\def\Sig{\Sigma}
\def\SB{^{\rm SB}}
\def\3D{_{\rm SB}}
\def\lGGA{_{\rm GGA}}
\def\Ham{\mathscr{H}}
\def\scr{\mathscr}

\def\mbf{\mathbf}
\def\ra{\rightarrow}
\newcommand{\act}{z}
\DeclarePairedDelimiter{\cl}{\lceil}{\rceil}
\def\Ai{\mathtt{Ai}}
\def\ss{\scriptscriptstyle}
\def\cw{\textcolor{white}}
\def\cb{\textcolor{blue}}
\def\red{\textcolor{red}}
\def\cm{\textcolor{magenta}}
\def\mc{\multicolumn}
\def\x{\times}
\def\mr{\multirow}

\def\pos{_{\rm pos}}
\def\lag{_{\rm lag}}
\def\upos{^{\rm pos}}
\def\1D{^{\rm 1D}}
\def\l1D{_{\rm 1D}}

\def\atanh{\text{atanh}}
\def\asech{\text{asech}}
\def\sign{\text{sign}}

%% file: Figs.tex
\begin{figure}[!htb]
\includegraphics[width=0.9\columnwidth]{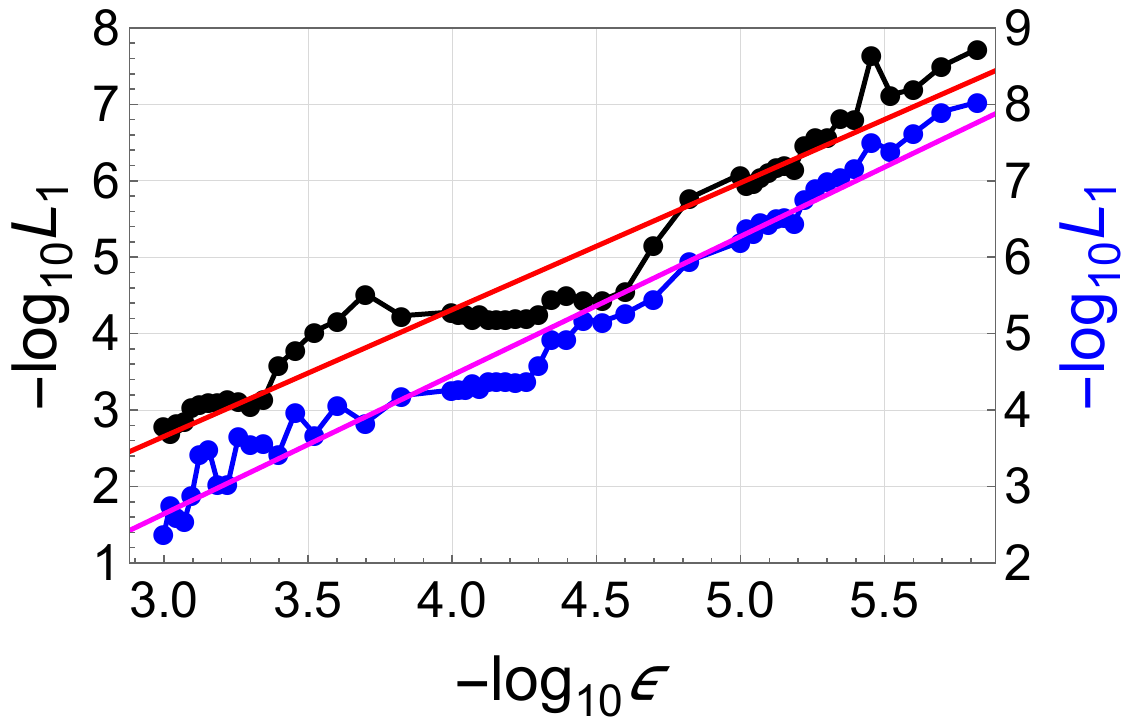}
\includegraphics[width=0.9\columnwidth]{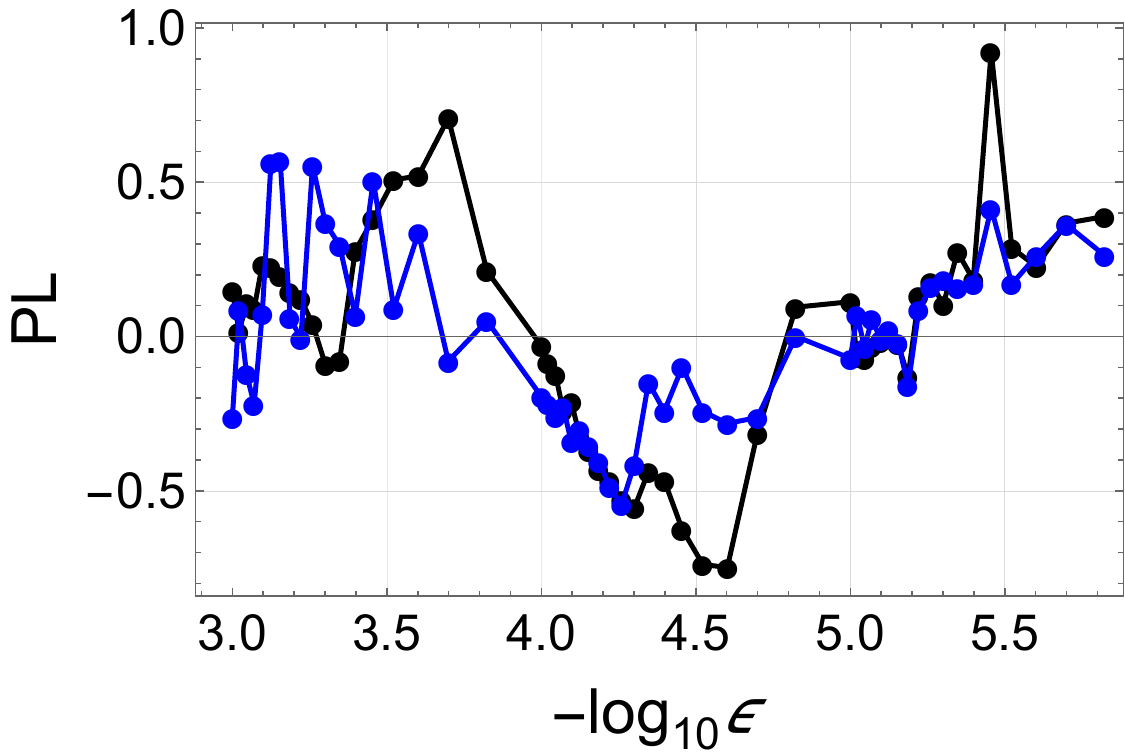}
\caption{2Z Ne}
\label{fig:2ZNe}
\end{figure}
\begin{figure}[!htb]
\includegraphics[width=0.9\columnwidth]{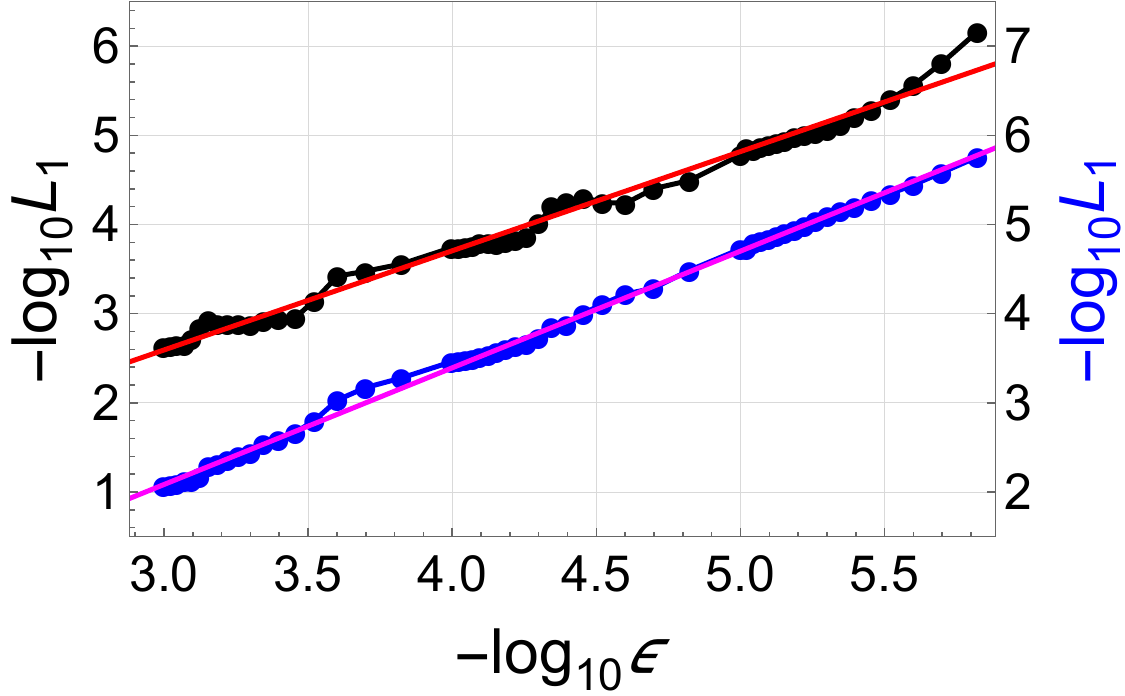}
\includegraphics[width=0.9\columnwidth]{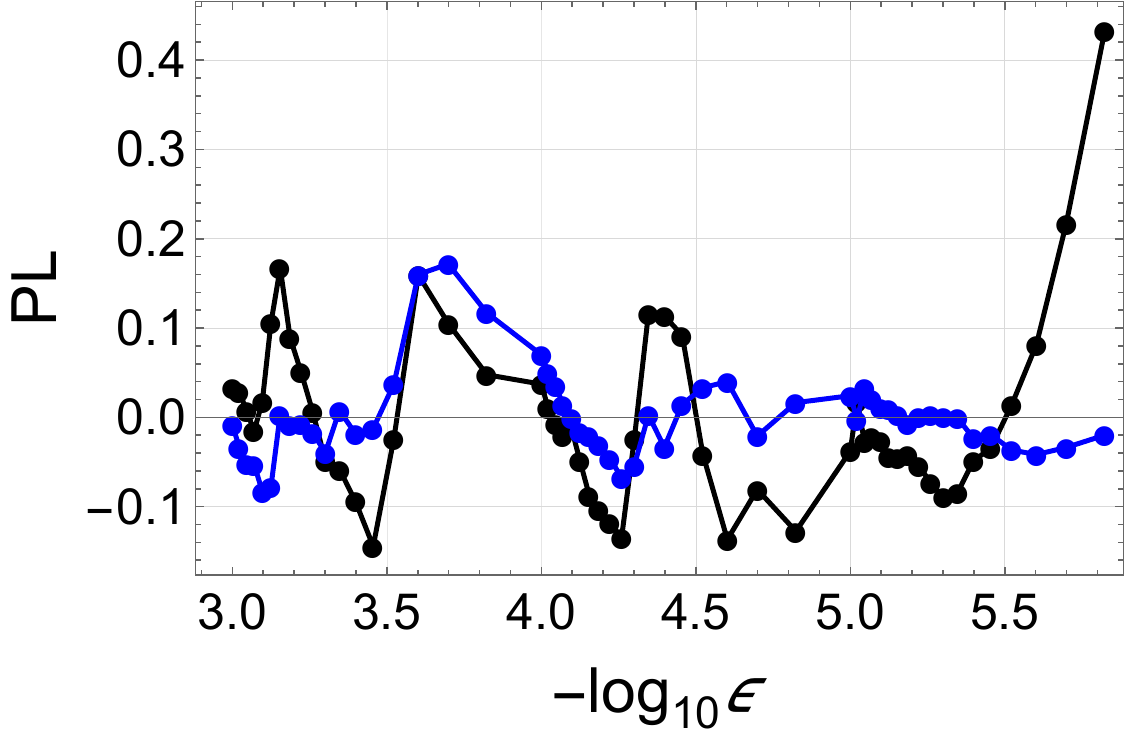}
\caption{4Z Ne}
\label{fig:4ZNe}
\end{figure}
\begin{figure}[!htb]
\includegraphics[width=0.9\columnwidth]{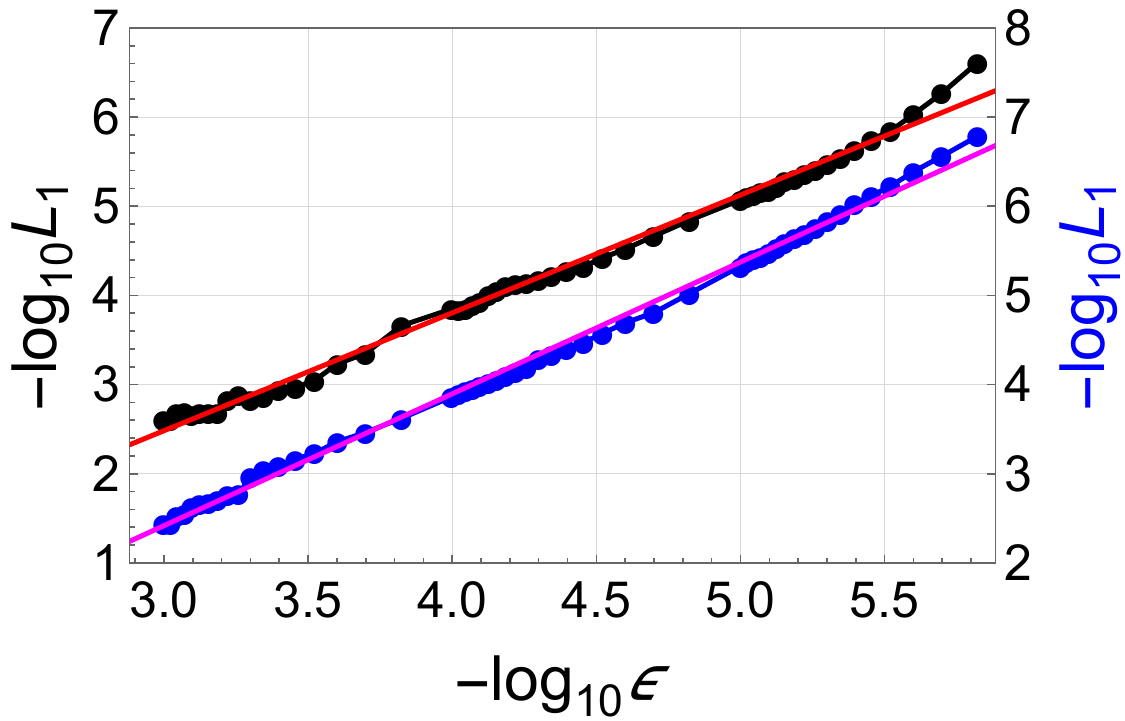}
\includegraphics[width=0.9\columnwidth]{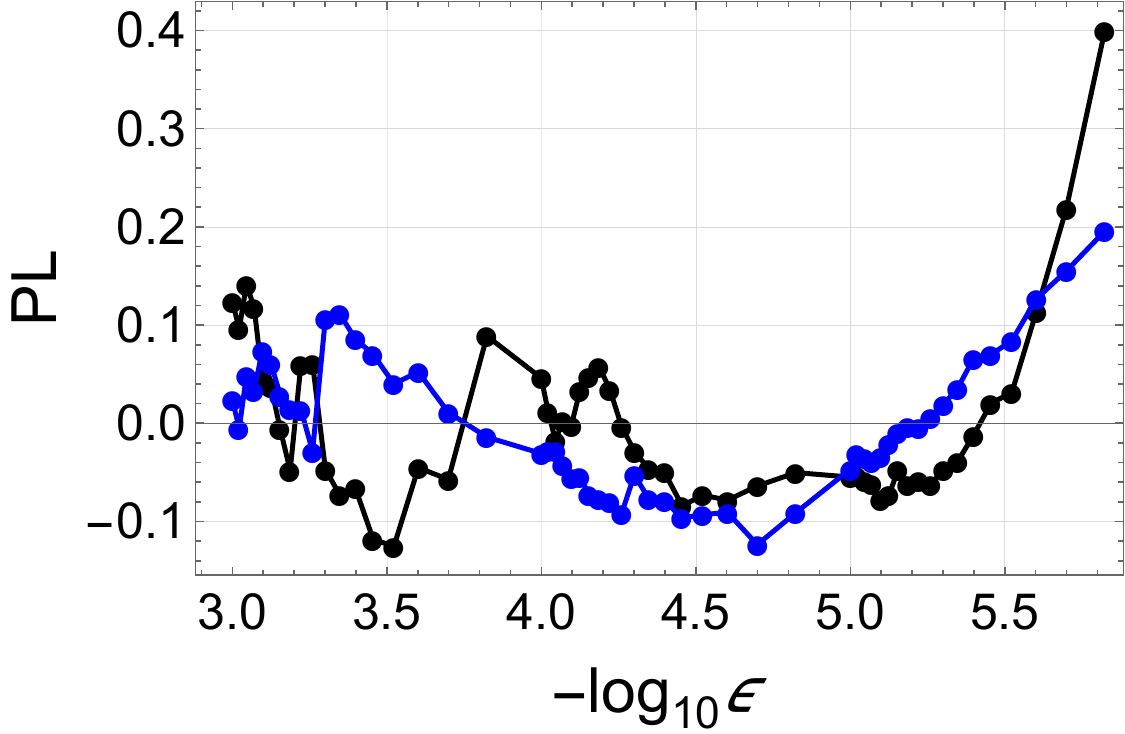}
\caption{2Z FH}
\label{fig:2ZHF}
\end{figure}
\begin{figure}[!htb]
\includegraphics[width=0.9\columnwidth]{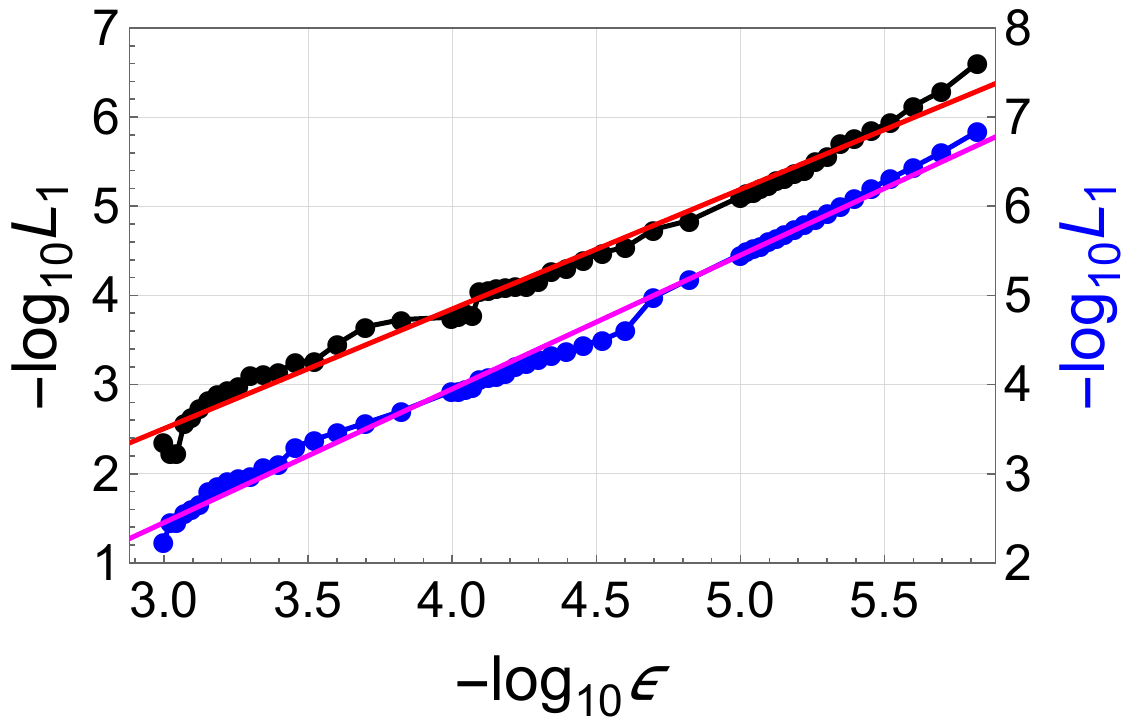}
\includegraphics[width=0.9\columnwidth]{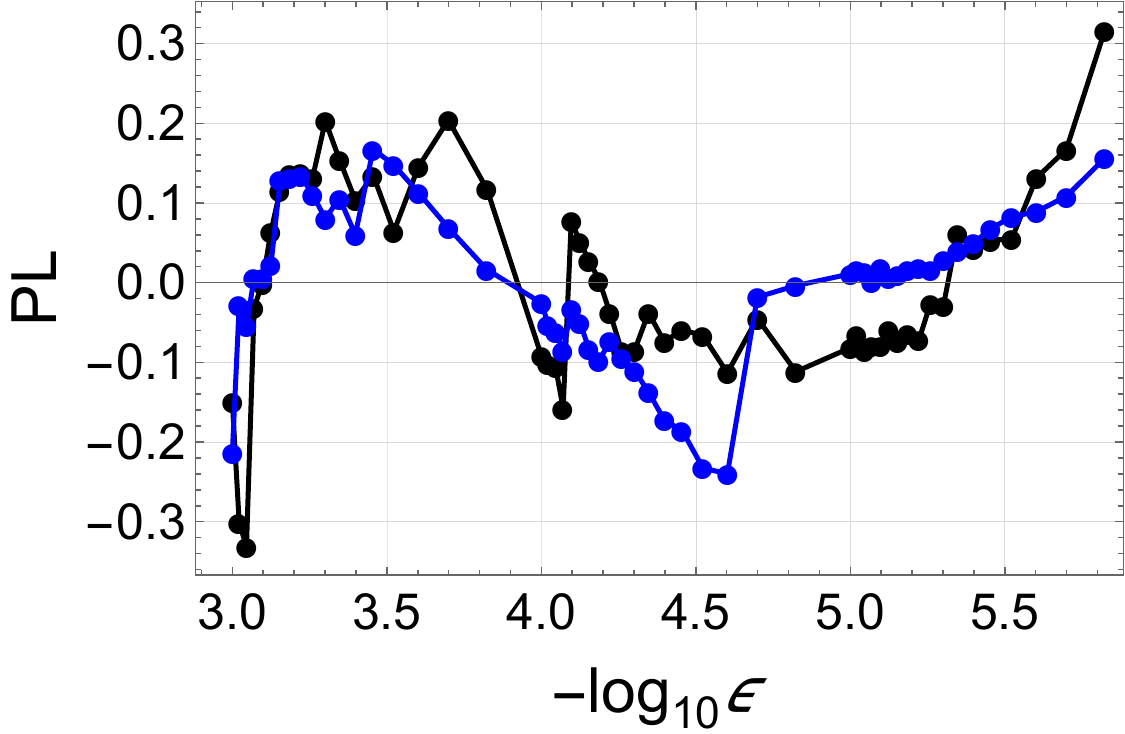}
\caption{Stretched 2Z FH}
\label{fig:sHF}
\end{figure}
\begin{figure}[!htb]
\includegraphics[width=0.9\columnwidth]{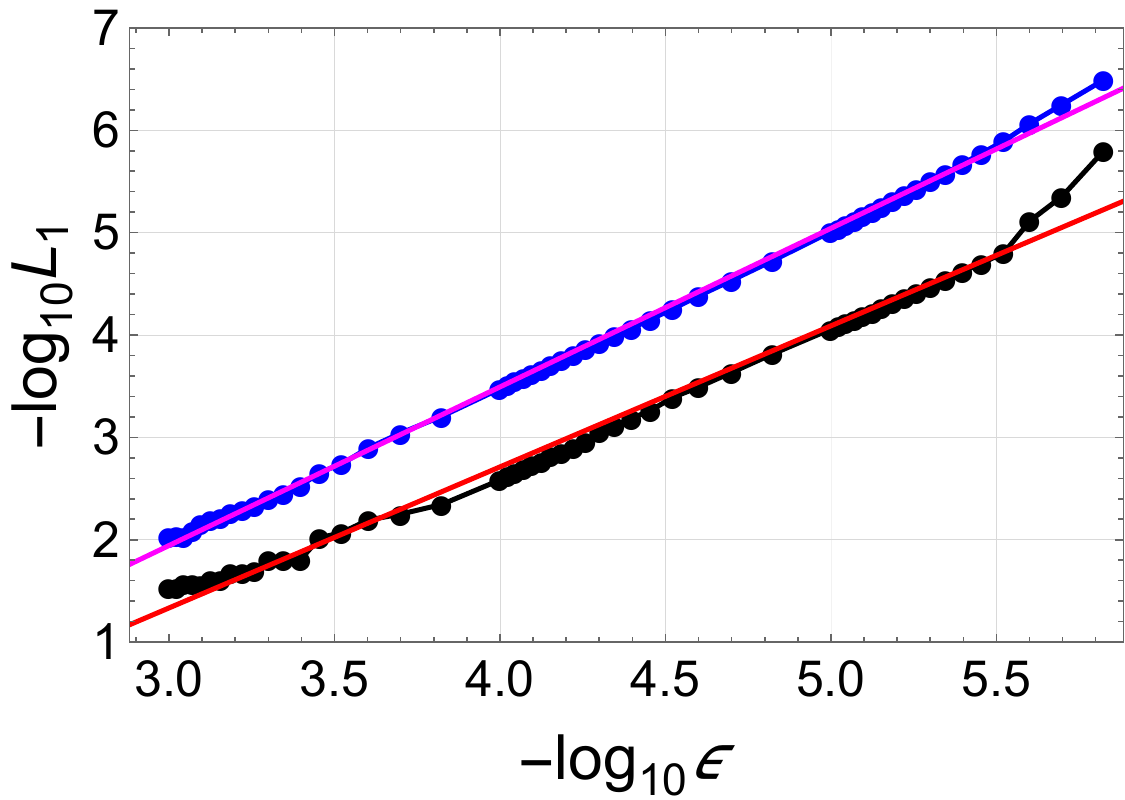}
\includegraphics[width=0.9\columnwidth]{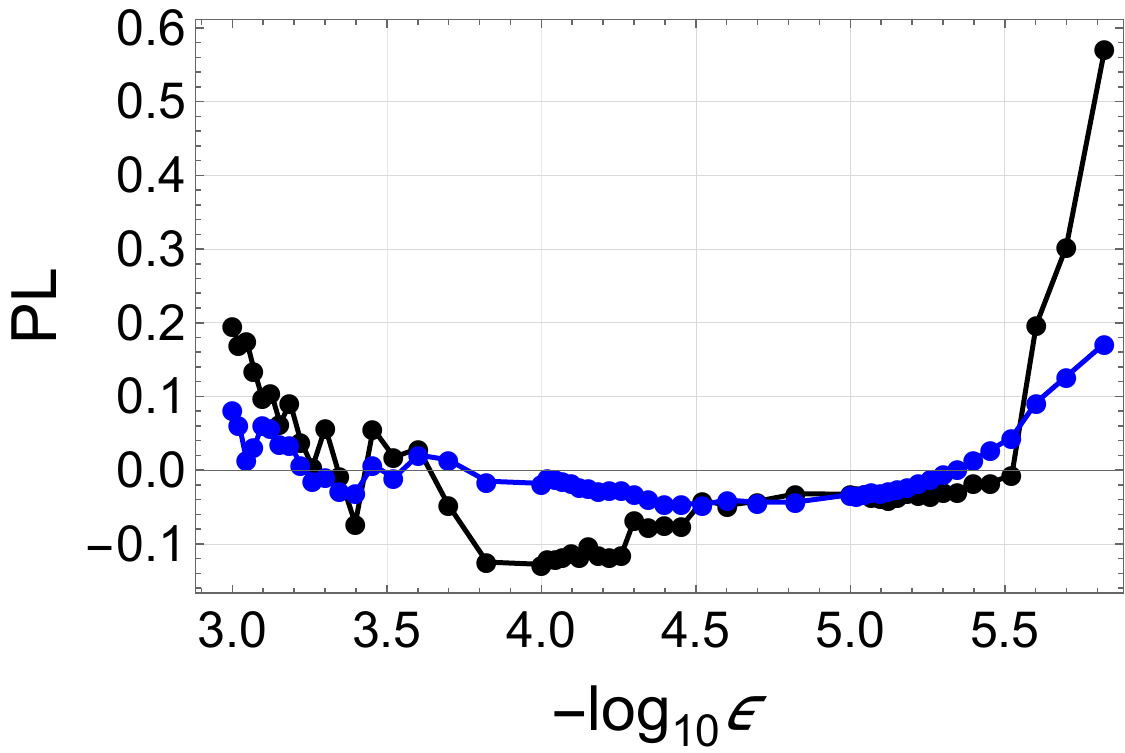}
\caption{2Z \CH2}
\label{fig:2ZCH2}
\end{figure}
\begin{figure}[!htb]
\includegraphics[width=0.9\columnwidth]{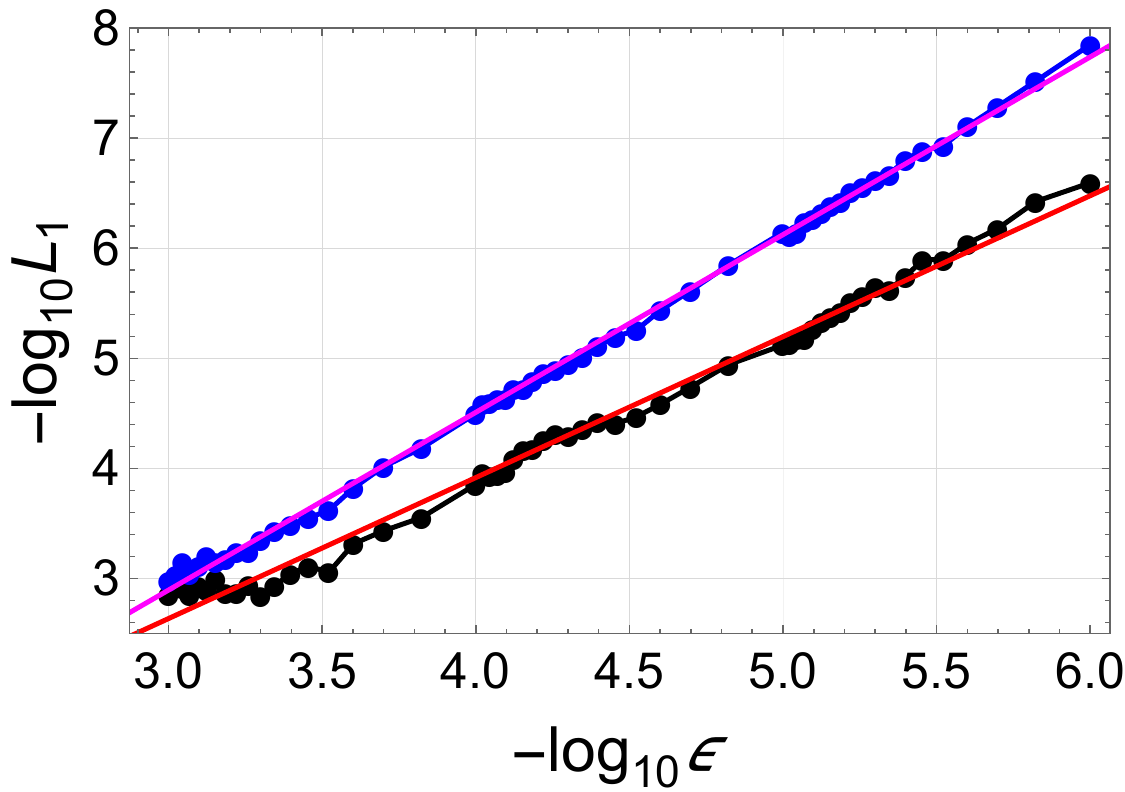}
\includegraphics[width=0.9\columnwidth]{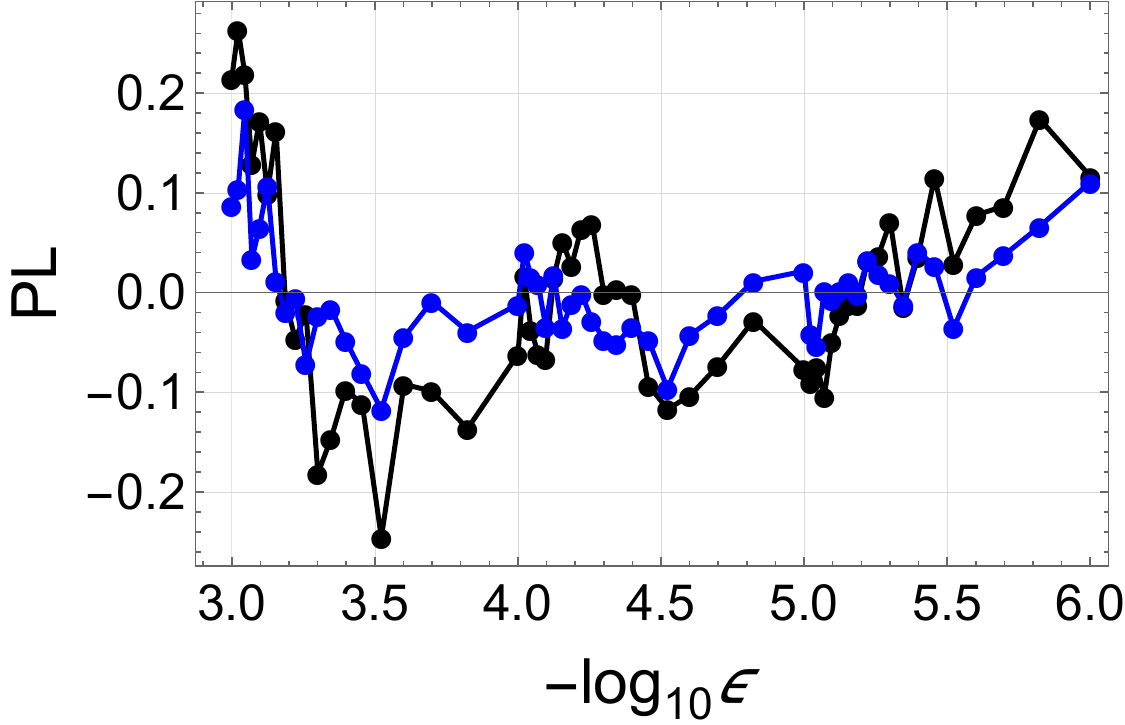}
\caption{2Z \BeH2}
\label{fig:2ZBeH2}
\end{figure}
\begin{figure}[!htb]
\includegraphics[width=0.9\columnwidth]{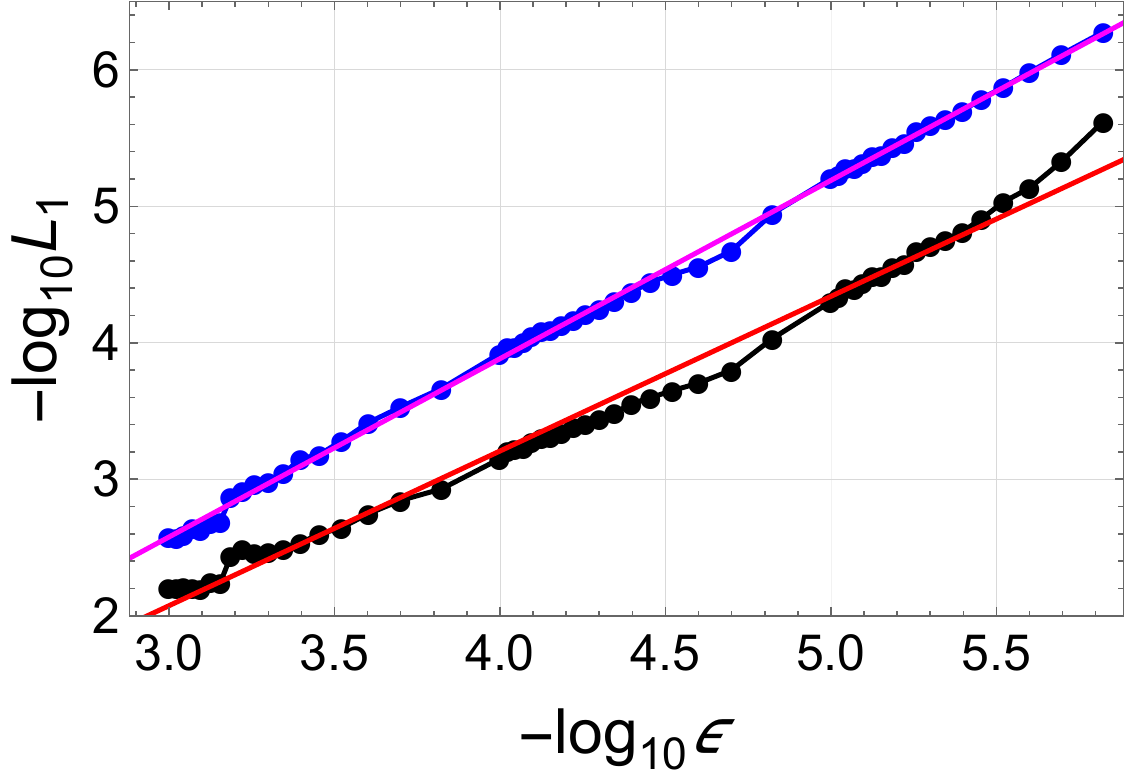}
\includegraphics[width=0.9\columnwidth]{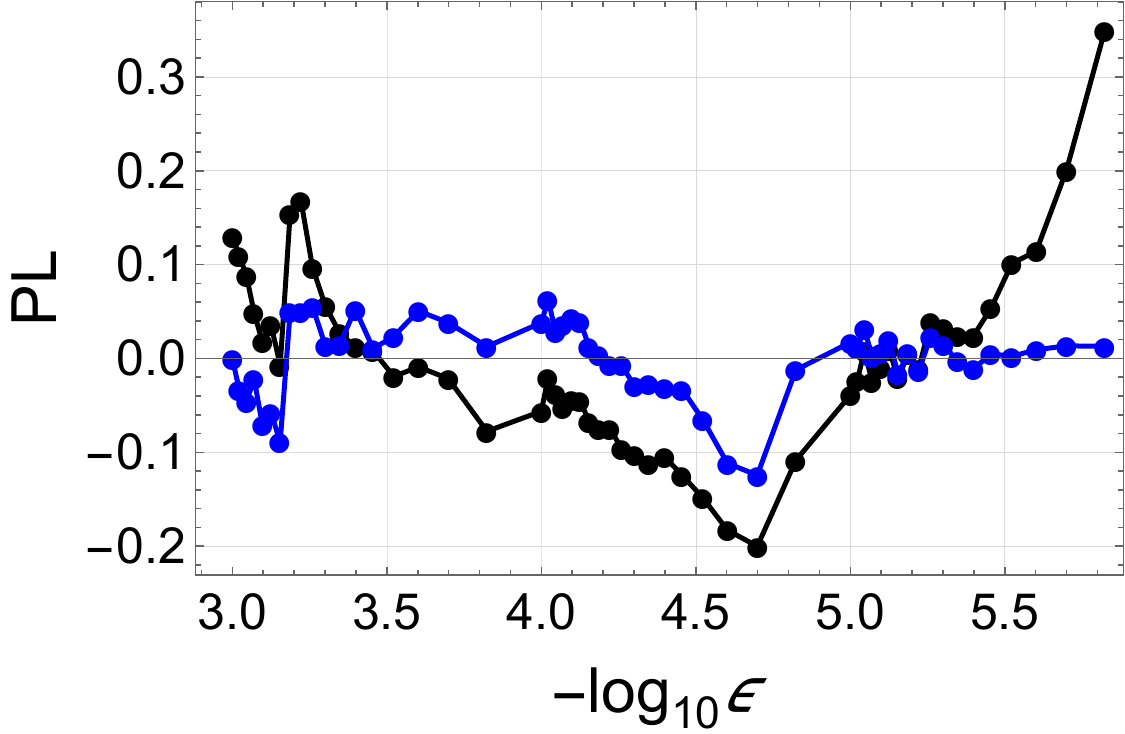}
\caption{4Z \BeH2}
\label{fig:4ZBeH2}
\end{figure}

\sec{Figures}
\label{sec:Fig}
These figures supplement Sec. \ref{sec:L1PT} and illustrate the patterns discussed there.  Figs. \ref{fig:2ZNe}-\ref{fig:4ZNe} show Ne, Figs. \ref{fig:2ZHF}-\ref{fig:sHF} FH (including stretched FH), Fig. \ref{fig:2ZCH2} \CH2, and Figs. \ref{fig:2ZBeH2}-\ref{fig:4ZBeH2} \BeH2.  Stretched FH (Table \ref{tab:G}) behaves like the equilibrium systems because SCI, as a multireference method, remains effective under strong correlation, unlike single-reference methods \cite{SO96,LZSU21}.  The plots follow the style of Figs. \ref{fig:2ZH2O} and \ref{fig:3ZCH2} in the main text, with offsets added where needed to reduce clutter.

\begin{figure}[!htb]
\includegraphics[width=0.9\columnwidth]{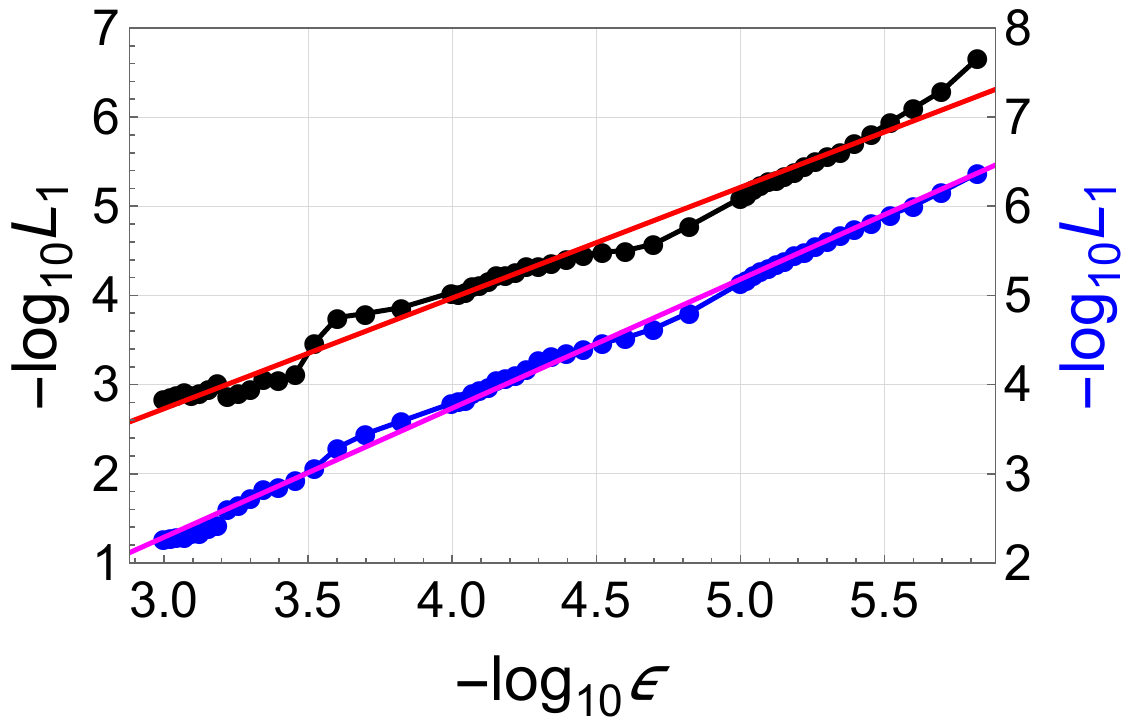}
\includegraphics[width=0.9\columnwidth]{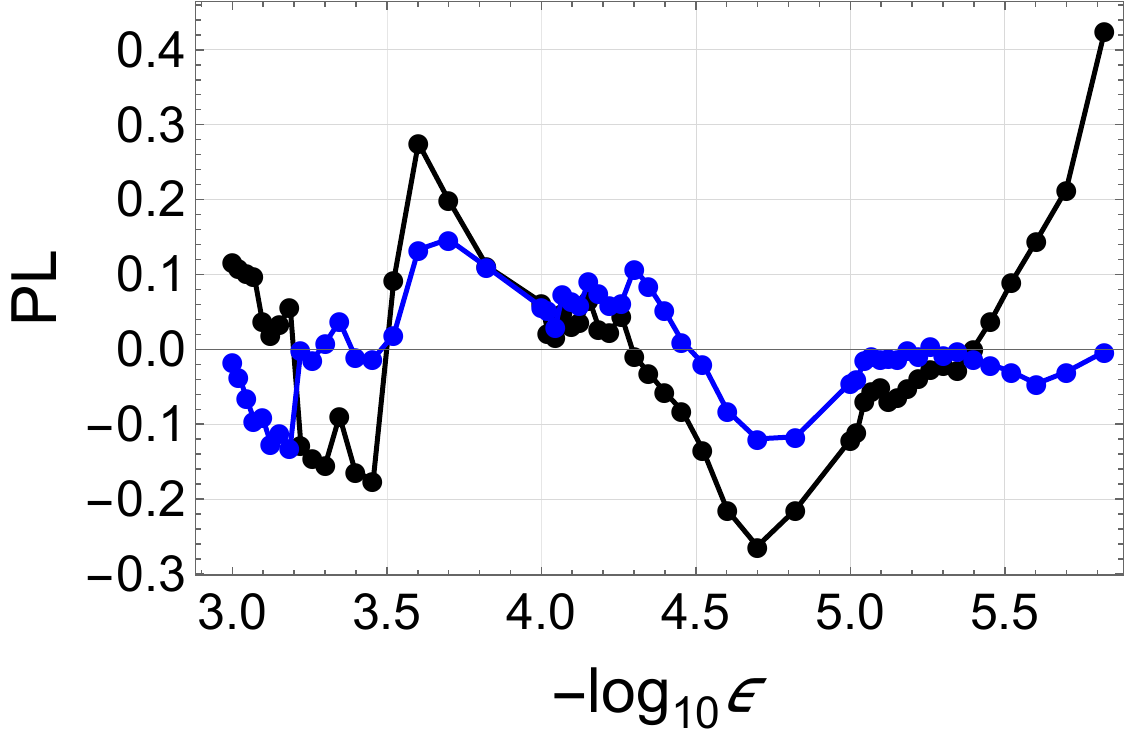}
\caption{3Z Ne}
\end{figure}

\begin{figure}[!htb]
\includegraphics[width=0.9\columnwidth]{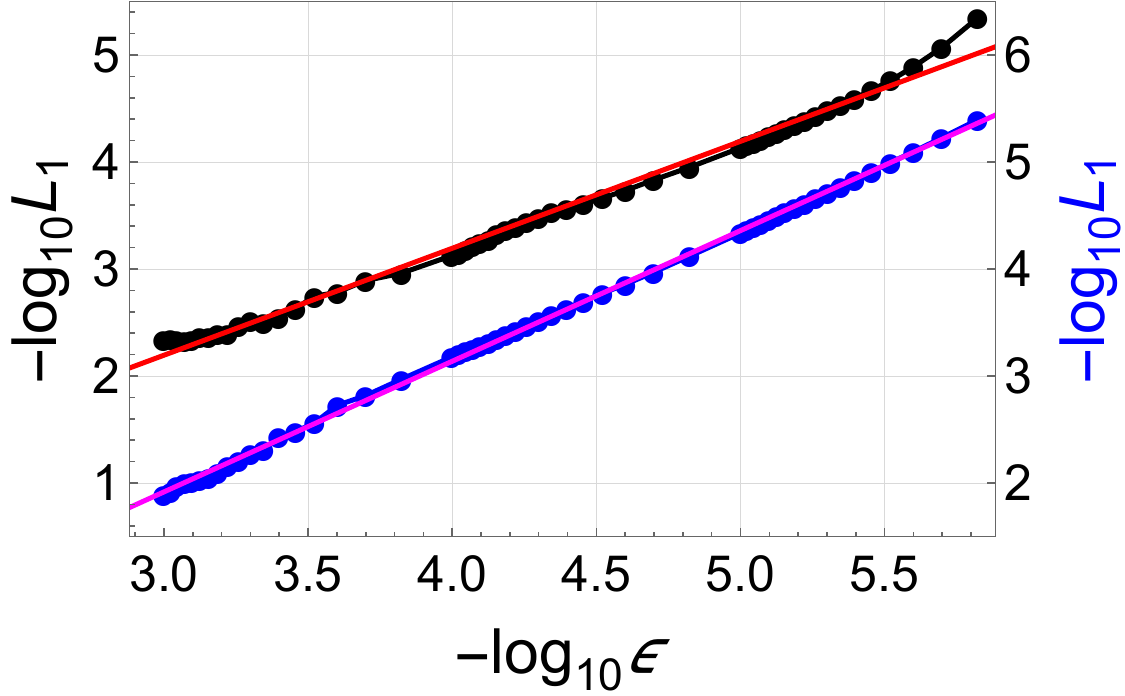}
\includegraphics[width=0.9\columnwidth]{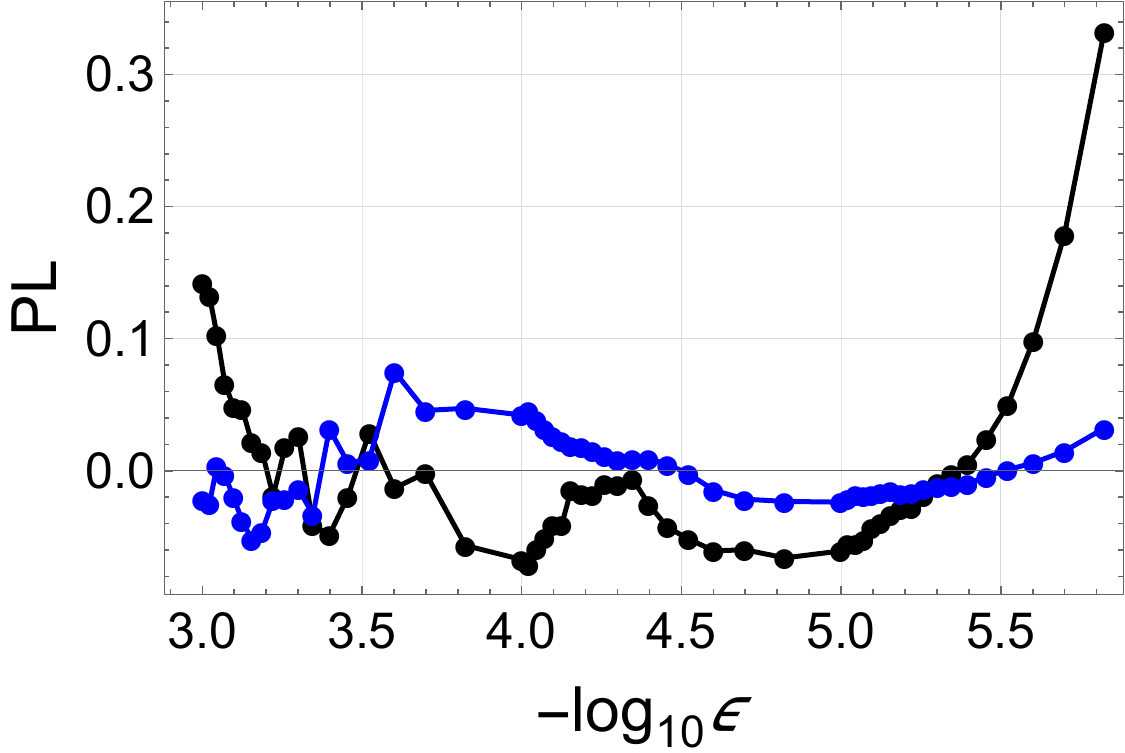}
\caption{3Z FH}
\end{figure}

\begin{figure}[!htb]
\includegraphics[width=0.9\columnwidth]{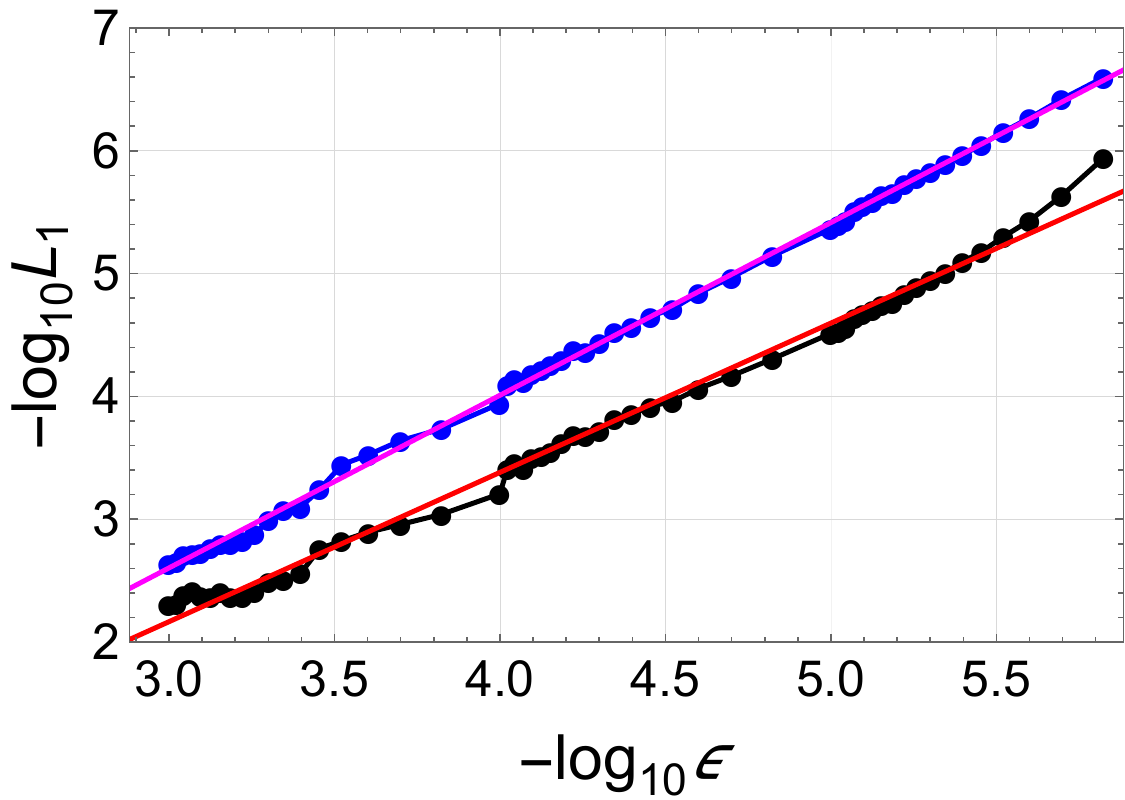}
\includegraphics[width=0.9\columnwidth]{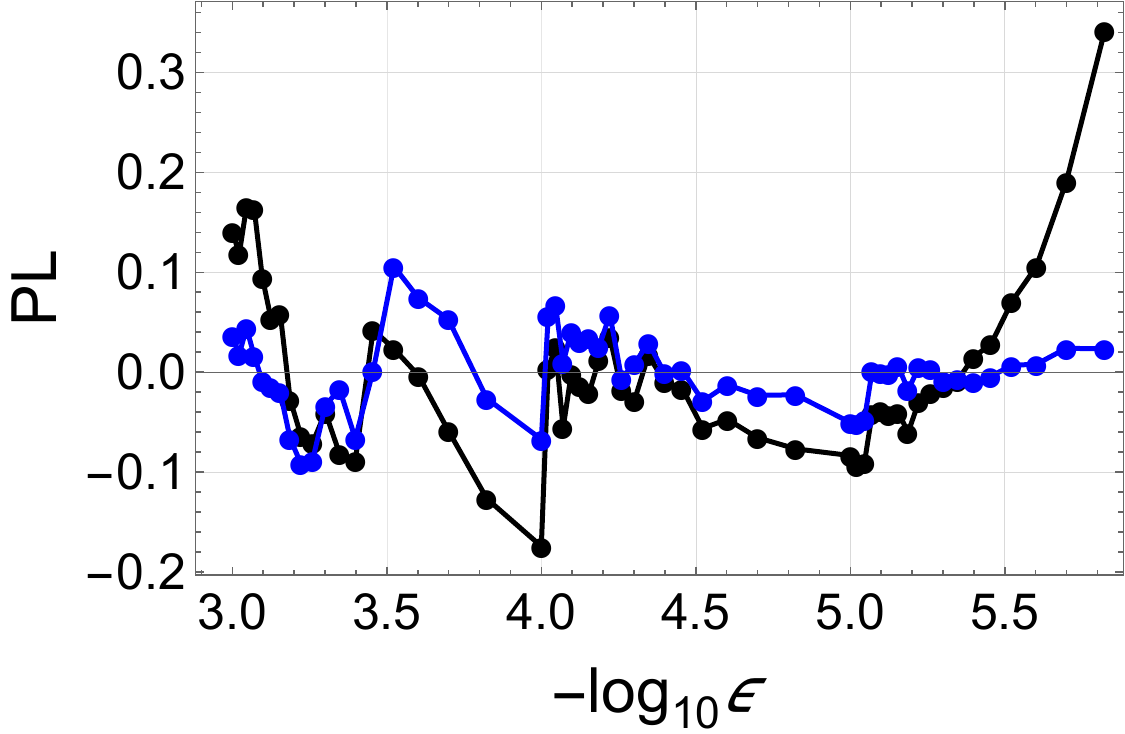}
\caption{3Z \BeH2}
\end{figure}

%% file: Tab.tex
\sec{Tables}
\label{sec:Tab}
Table \ref{tab:EcSI} shows residual correlation energies and the fraction recovered by PT2.  Table \ref{tab:ASI} gives slopes from fitting Eq. (\ref{L1Lin}).  Table \ref{tab:FitSI} lists $R^2$ values, total determinant counts, and benchmark information.  Table \ref{tab:CUT} gives the UV/IR cutoffs used to generate Tables \ref{tab:A}, \ref{tab:Fit}, \ref{tab:ASI}, and \ref{tab:FitSI}.  Table \ref{tab:G} gives molecular geometries.

\begin{table}
$\begin{array}{|c|c|l|l|l|l|l|l|}
\hline
\mc{2}{|c|}{} & \mc{3}{c|}{E_{\sss{R}}} & \mc{3}{c|}{-\D E/E_{\sss{R}}}\\
\hline
\text{System} & N & \mc{1}{c|}{\text{2Z}} & \mc{1}{c|}{\text{3Z}} & \mc{1}{c|}{\text{4Z}} & \mc{1}{c|}{\text{2Z}} & \mc{1}{c|}{\text{3Z}} & \mc{1}{c|}{\text{4Z}} \\
\hline
\text{Li}    &  3 & 0.0095 & 0.12  & 0.40                  & 1.000 & 0.988 & 0.982     \\
\text{Be}    &  4 & 0.015  & 0.097 & 0.18                  & 1.000 & 1.010 & 1.044     \\
\text{B}     &  5 & 0.071  & 0.46  & 0.65                  & 1.000 & 1.018 & 1.073     \\
\text{C}     &  6 & 0.32   & 1.1   & 1.5                   & 0.997 & 1.039 & 1.092     \\
\text{N}     &  7 & 0.54   & 2.1   & 3.3                   & 1.003 & 1.036 & 1.102     \\
\text{O}     &  8 & 0.76   & 2.3   & 4.6                   & 0.717 & 0.960 & 0.792     \\
\text{F}     &  9 & 1.1    & 5.2   & 6.5                   & 1.014 & 1.039 & 1.109     \\
\text{Ne}    & 10 & 12     & 8.5   & 11                    & 1.003 & 1.043 & 1.096     \\
\text{\Li2}  &  6 & 0.12   & 0.47  & 0.84                  & 1.009 & 0.943 & 0.921     \\
\text{\Be2}  &  8 & 1.3    & 2.9   & 4.9                   & 1.003 & 0.991 & 0.980     \\
\text{\B2}   & 10 & 7.2    & 13    & 16                    & 0.959 & 1.002 & 1.017     \\
\text{LiH}   &  4 & 0.073  & 0.35  & 0.12                  & 0.954 & 0.827 & 0.916     \\
\text{BH}    &  6 & 0.30   & 1.3   & 1.4                   & 0.973 & 1.007 & 1.025     \\
\text{CH}    &  7 & 0.84   & 2.4   & 3.2                   & 0.993 & 1.044 & 1.086     \\
\text{\OH+}  &  8 & 0.84   & 3.3   & 4.7                   & 1.029 & 1.075 & 1.116     \\
\text{NH}    &  8 & 1.3    & 4.7   & 6.5                   & 1.031 & 1.068 & 1.109     \\
\text{LiB}   &  8 & 0.87   & 3.0   & 5.0                   & 0.971 & 0.999 & 0.991     \\
\text{FH}    & 10 & 2.6    & 7.6   & 11                    & 1.058 & 1.084 & 1.129     \\
\text{\BeH2} &  6 & 0.26   & 1.0   & 1.5                   & 0.97  & 0.94  & 1.00      \\
\text{\NH2+} &  8 & 1.6    & 4.2   & 5.4                   & 1.03  & 1.07  & 1.12      \\
\text{\CH2}  &  8 & 3.1    & 6.1   & 8.6                   & 1.01  & 1.06  & 1.06      \\
\text{\BH3}  &  8 & 3.3    & 6.3   & 7.2                   & 1.00  & 1.01  & 1.02      \\
\text{\CH3}  &  9 & 5.5    & 9.9   & 12                    & 1.01  & 1.05  & 1.09      \\
\text{\H2O}  & 10 & 3.9    & 9.1   & 12                    & 1.05  & 1.09  & 1.13      \\
\text{\CH4}  & 10 & 18     & 21    & \mc{1}{c|}{\text{NA}} & 1.00  & 1.05  & \mc{1}{c|}{\text{NA}} \\
\hline
\end{array}$
\caption{Same as Table \ref{tab:Ec} but for more systems.}
\label{tab:EcSI}
\end{table}

\begin{table}
$\begin{array}{|c|c|c|c|}
\hline
\text{System} & \text{2Z} & \text{3Z} & \text{4Z} \\
\hline
\text{Li}    & 1.599 & 1.084 & 0.922 \\
\text{Be}    & 0.502 & 1.244 & 1.219 \\
\text{B}     & 1.907 & 1.559 & 1.322 \\
\text{C}     & 1.540 & 1.302 & 1.158 \\
\text{N}     & 1.336 & 1.438 & 1.204 \\
\text{O}     & 1.716 & 1.292 & 1.240 \\
\text{F}     & 1.902 & 1.194 & 0.954 \\
\text{Ne}    & 1.718 & 1.075 & 1.014 \\
\text{\Li2}  & 0.736 & 1.052 & 1.154 \\
\text{\Be2}  & 1.224 & 0.995 & 0.855 \\
\text{\B2}   & 1.233 & 0.982 & 0.869 \\
\text{LiH}   & 0.947 & 0.953 & 1.019 \\
\text{BH}    & 1.291 & 1.192 & 1.087 \\
\text{\OH+}  & 1.437 & 1.213 & 1.166 \\
\text{NH}    & 1.378 & 1.120 & 1.088 \\
\text{LiB}   & 1.149 & 1.007 & 0.953 \\
\text{FH}    & 1.362 & 1.043 & 1.009 \\
\text{\BeH2} & 1.334 & 1.170 & 1.077 \\
\text{\NH2+} & 1.414 & 1.112 & 1.045 \\
\text{\CH2}  & 1.341 & 1.064 & 0.966 \\
\text{\BH3}  & 1.221 & 0.987 & 0.827 \\
\text{\CH3}  & 1.147 & 0.960 & 0.884 \\
\text{\H2O}  & 1.212 & 0.972 & 0.910 \\
\hline
\end{array}$
\caption{Same as Table \ref{tab:A} but for more systems.}
\label{tab:ASI}
\end{table}

\begin{table*}
$\begin{array}{|c|c|c|c|c|c|c|l|c|c|c|l|c|c|}
\hline
\mc{2}{|c|}{} & \mc{4}{c|}{\text{2Z}} & \mc{4}{c|}{\text{3Z}} & \mc{4}{c|}{\text{4Z}}\\
\hline
\text{System} & N & R^2 & N\Det & N\Ben & 10^6\eps\Ben & R^2 & \mc{1}{c|}{N\Det} & N\Ben & 10^6\eps\Ben & R^2 & \mc{1}{c|}{N\Det} & N\Ben & 10^6\eps\Ben \\
\hline
\text{Li}    & 3&0.688& 1.3\x10^3 & 4.0\x10^2 & 1 & 0.758 & 1.3\x10^4    & 3.1\x10^3 & 1 & 0.767 & 8.2\x10^4    & 1.4\x 10^4 & 1\\
\text{Be}    & 4&0.957& 8.3\x10^3 & 3.3\x10^3 & 1 & 0.961 & 1.9\x10^5    & 3.9\x10^4 & 1 & 0.939 & 2.2\x10^6    & 1.0\x 10^5 & 1\\
\text{B}     & 5&0.982& 3.3\x10^4 & 1.5\x10^4 & 1 & 0.997 & 1.8\x10^6    & 4.0\x10^5 & 1 & 0.993 & 3.9\x10^7    & 2.3\x 10^6 & 1\\
\text{C}     & 6&0.988& 1.3\x10^5 & 5.3\x10^4 & 1 & 0.998 & 1.6\x10^7    & 2.2\x10^6 & 1 & 0.993 & 6.9\x10^8    & 1.5\x 10^7 & 1\\
\text{N}     & 7&0.873& 3.6\x10^5 & 6.8\x10^4 & 1 & 0.974 & 1.1\x10^8    & 2.6\x10^6 & 1 & 0.945 & 8.9\x10^9    & 1.6\x 10^7 & 1\\
\text{O}     & 8&0.985& 1.0\x10^6 & 3.1\x10^5 & 1 & 0.997 & 7.5\x10^8    & 1.6\x10^7 & 1 & 0.993 & 1.2\x10^{11} & 6.7\x 10^7 & 2\\
\text{F}     & 9&0.974& 2.0\x10^6 & 4.8\x10^5 & 1 & 0.994 & 3.9\x10^9    & 3.1\x10^7 & 1 & 0.989 & 1.2\x10^{12} & 7.3\x 10^7 & 3\\
\text{Ne}    &10&0.978& 4.0\x10^6 & 6.9\x10^5 & 1 & 0.966 & 2.0\x10^{10} & 4.1\x10^7 & 1 & 0.936 & 1.2\x10^{13} & 8.6\x 10^7 & 3\\
\text{\Li2}  & 6&0.947& 1.1\x10^7 & 6.5\x10^4 & 1 & 0.983 & 1.2\x10^9    & 9.1\x10^5 & 1 & 0.995 & 4.7\x10^{10} & 3.3\x10^6  & 1\\
\text{\Be2}  & 8&0.998& 4.2\x10^8 & 1.2\x10^6 & 1 & 0.986 & 2.4\x10^{11} & 1.7\x10^7 & 1 & 0.979 & 3.3\x10^{13} & 6.0\x10^7  & 1\\
\text{\B2}   &10&0.999& 9.7\x10^9 & 7.5\x10^6 & 1 & 0.998 & 3.0\x10^{13} & 1.2\x10^8 & 1 & 0.998 & 1.5\x10^{16} & 1.0\x10^8  & 4\\
\text{LiH}   & 4&0.864& 2.9\x10^4 & 7.4\x10^3 & 1 & 0.923 & 8.9\x10^5    & 1.2\x10^5 & 1 & 0.982 & 1.3\x10^7    & 5.5\x10^5  & 1\\
\text{BH}    & 6&0.991& 9.4\x10^5 & 1.4\x10^5 & 1 & 0.989 & 1.8\x10^8    & 4.3\x10^6 & 1 & 0.989 & 9.8\x10^9    & 1.8\x10^7  & 1\\
\text{\OH+}  & 8&0.995& 1.5\x10^7 & 7.7\x10^5 & 1 & 0.998 & 1.8\x10^{10} & 2.3\x10^7 & 1 & 0.999 & 4.1\x10^{12} & 6.4\x10^7  & 2\\
\text{NH}    & 8&0.996& 1.5\x10^7 & 9.1\x10^5 & 1 & 0.997 & 1.8\x10^{10} & 2.9\x10^7 & 1 & 0.997 & 4.1\x10^{12} & 7.7\x10^7  & 2\\
\text{LiB}   & 8&0.998& 4.2\x10^8 & 1.4\x10^6 & 1 & 0.987 & 2.4\x10^{11} & 2.2\x10^7 & 1 & 0.984 & 3.3\x10^{13} & 4.0\x10^7  & 2\\
\text{FH}    &10&0.997& 1.4\x10^8 & 3.6\x10^6 & 1 & 0.996 & 1.2\x10^{12} & 6.3\x10^7 & 2 & 0.998 & 1.1\x10^{15} & 8.2\x10^7  & 6\\
\text{\BeH2} & 6&0.997& 4.1\x10^6 & 2.5\x10^5 & 1 & 0.998 & 9.5\x10^8    & 3.8\x10^6 & 1 & 0.986 & 6.1\x10^{10} & 1.5\x10^7  & 1\\
\text{\NH2+} & 8&0.999& 1.1\x10^8 & 2.3\x10^6 & 1 & 0.999 & 1.8\x10^{11} & 4.5\x10^7 & 1 & 0.999 & 4.8\x10^{13} & 6.6\x10^7  & 3\\
\text{\CH2}  & 8&0.998& 1.1\x10^8 & 3.0\x10^6 & 1 & 0.998 & 1.8\x10^{11} & 5.6\x10^7 & 1 & 0.999 & 4.8\x10^{13} & 8.9\x10^7  & 3\\
\text{\BH3}  & 8&0.998& 5.6\x10^8 & 4.8\x10^6 & 1 & 0.997 & 1.1\x10^{12} & 6.9\x10^7 & 1 & 0.999 & 3.1\x10^{14} & 6.6\x10^7  & 3\\
\text{\CH3}  & 9&0.999& 2.8\x10^9 & 1.0\x10^7 & 1 & 0.999 & 1.4\x10^{13} & 7.0\x10^7 & 2 & 1.000 & 8.8\x10^{15} & 7.9\x10^7  & 5\\
\text{\H2O}  &10&0.999& 1.8\x10^9 & 8.6\x10^6 & 1 & 0.998 & 2.1\x10^{13} & 8.9\x10^7 & 2 & 0.999 & 2.4\x10^{16} & 8.8\x10^7  & 7\\
\hline
\end{array}$
\caption{Same as Table \ref{tab:Fit} but for more systems.}
\label{tab:FitSI}
\end{table*}

\begin{table}
$\begin{array}{|c|c|c|c|c|c|c|}
\hline
\text{System} & \mc{2}{c|}{\text{2Z}} & \mc{2}{c|}{\text{3Z}} & \mc{2}{c|}{\text{4Z}}\\
\hline
& \text{UV} & \text{IR} & \text{UV} & \text{IR} & \text{UV} & \text{IR} \\
\hline
\text{Li}    & 1    & 2 & 1    & 2  & 1    & 2  \\
\text{Be}    & 1    & 5 & 3/5  & 2  & 1    & 2  \\
\text{B}     & 1    & 2 & 1    & 5  & 1    & 3  \\
\text{C}     & 7/10 & 2 & 1    & 6  & 1    & 4  \\
\text{N}     & 1    & 2 & 1    & 2  & 1    & 2  \\
\text{O}     & 1    & 8 & 9/10 & 6  & 1    & 5  \\
\text{F}     & 1    & 2 & 1    & 5  & 7/10 & 5  \\
\text{Ne}    & 9/10 & 4 & 1    & 2  & 1    & 5  \\
\text{\Li2}  & 1    & 2 & 1    & 2  & 1    & 2  \\
\text{\Be2}  & 1    & 3 & 1    & 4  & 1    & 6  \\
\text{\B2}   & 7/10 & 5 & 3/5  & 7  & 7/10 & 20 \\
\text{LiH}   & 1    & 2 & 1    & 2  & 1    & 2  \\
\text{BH}    & 1    & 7 & 1    & 4  & 1    & 3  \\
\text{\OH+}  & 1    & 6 & 1    & 4  & 1    & 5  \\
\text{NH}    & 1    & 7 & 1    & 4  & 1    & 7  \\
\text{LiB}   & 1    & 2 & 1    & 3  & 1    & 6  \\
\text{FH}    & 1    & 5 & 1    & 5  & 1    & 20 \\
\text{\BeH2} & 1    & 3 & 1    & 3  & 1    & 4  \\
\text{\NH2+} & 1    & 2 & 1    & 5  & 1    & 20 \\
\text{\CH2}  & 1    & 5 & 1    & 6  & 1    & 30 \\
\text{\BH3}  & 1    & 3 & 1    & 5  & 1    & 40 \\
\text{\CH3}  & 4/5  & 6 & 4/5  & 20 & 1    & 40 \\
\text{\H2O}  & 1    & 3 & 1    & 6  & 1    & 40 \\
\hline
\end{array}$
\caption{UV/IR $\eps$ cutoffs for Tables \ref{tab:A}, \ref{tab:Fit}, \ref{tab:ASI}, and \ref{tab:FitSI}, multiplied by $10^3$/$10^6$.}
\label{tab:CUT}
\end{table}

\begin{table}
$\begin{array}{|c|c|r|r|r|}
\hline
\text{System} & \text{Atom} & \mc{1}{c|}{x} & \mc{1}{c|}{y} & \mc{1}{c|}{z} \\
\hline
\mr{2}{*}{\text{\Li2}}  & \text{Li} &       0 &       0 &       0 \\
                        & \text{Li} &       0 &       0 &  2.6730 \\ \hline
\mr{2}{*}{\text{\Be2}}  & \text{Be} &       0 &       0 &       0 \\
                        & \text{Be} &       0 &       0 &  2.4500 \\ \hline             
\mr{2}{*}{\text{\B2}}   & \text{B}  &       0 &       0 &       0 \\
                        & \text{B}  &       0 &       0 &  1.5900 \\ \hline
\mr{2}{*}{\text{LiH}}   & \text{Li} &       0 &       0 &       0 \\
                        & \text{H}  &       0 &       0 &  1.5950 \\ \hline
\mr{2}{*}{\text{BH}}    & \text{B}  &       0 &       0 &       0 \\
                        & \text{H}  &       0 &       0 &  1.2320 \\ \hline
\mr{2}{*}{\text{\OH+}}  & \text{O}  &       0 &       0 &       0 \\
                        & \text{H}  &       0 &       0 &  1.0270 \\ \hline
\mr{2}{*}{\text{NH}}    & \text{N}  &       0 &       0 &       0 \\
                        & \text{H}  &       0 &       0 &  1.0360 \\ \hline
\mr{2}{*}{\text{LiB}}   & \text{B}  &       0 &       0 &       0 \\
                        & \text{Li} &       0 &       0 &  2.3300 \\ \hline
\mr{2}{*}{\text{FH}}    & \text{F}  &       0 &       0 &       0 \\
                        & \text{H}  &       0 &       0 &  0.9168 \\ \hline
\mr{2}{*}{\text{sFH}}   & \text{F}  &       0 &       0 &       0 \\
                        & \text{H}  &       0 &       0 &       2 \\ \hline
\mr{3}{*}{\text{\BeH2}} & \text{Be} &       0 &       0 &       0 \\
                        & \text{H}  &       0 &       0 &  1.3302 \\
                        & \text{H}  &       0 &       0 & -1.3302 \\ \hline
\mr{3}{*}{\text{\NH2+}} & \text{N}  &       0 &       0 &  0.0587 \\
                        & \text{H}  &       0 &  0.9843 & -0.2055 \\
                        & \text{H}  &       0 & -0.9843 & -0.2055 \\ \hline
\mr{3}{*}{\text{\CH2}}  & \text{C}  &       0 &       0 &  0.1091 \\
                        & \text{H}  &       0 &  0.9762 & -0.3273 \\
                        & \text{H}  &       0 & -0.9762 & -0.3273 \\ \hline
\mr{4}{*}{\text{\BH3}}  & \text{B}  &       0 &       0 &       0 \\
                        & \text{H}  &       0 &  1.1872 &       0 \\
                        & \text{H}  &  1.0282 & -0.5936 &       0 \\
                        & \text{H}  & -1.0282 & -0.5936 &       0 \\ \hline
\mr{4}{*}{\text{\CH3}}  & \text{C}  &       0 &       0 &       0 \\
                        & \text{H}  &       0 &  1.0705 &       0 \\
                        & \text{H}  &  0.9270 & -0.5352 &       0 \\
                        & \text{H}  & -0.9270 & -0.5352 &       0 \\ \hline
\mr{3}{*}{\text{\H2O}}  & \text{O}  &       0 &       0 &  0.1128 \\
                        & \text{H}  &       0 &  0.7515 & -0.4512 \\
                        & \text{H}  &       0 & -0.7515 & -0.4512 \\ \hline
\mr{5}{*}{\text{\CH4}}  & \text{C}  &       0 &       0 &       0 \\
                        & \text{H}  &  0.6244 &  0.6244 &  0.6244 \\
                        & \text{H}  & -0.6244 & -0.6244 &  0.6244 \\
                        & \text{H}  & -0.6244 &  0.6244 & -0.6244 \\
                        & \text{H}  &  0.6244 & -0.6244 & -0.6244 \\
\hline
\end{array}$
\caption{Molecular geometries in Angstroms.}
\label{tab:G}
\end{table}

%% file: DenDer.tex
\sec{Deriving the analytic $L_1$ formula}
\label{sec:DenDer}
We derive Eq. (\ref{L1PT}) using first-order ENPT and \textit{ideal ordering}, later restoring the notation of the main text. The FCI and SCI wavefunctions are
\begin{equation}
\ket{\Psi\FCI} = \sum_{n = 1}^{N\Det} C_n \ket{n}, \qquad \ket{\Psi\SCI} = \sum_{n = 1}^{\scr{N}} c_n \ket{n},
\end{equation}
where $\scr{N} \leq N\Det$ is the number of variational determinants. Equations (\ref{PT0}) and (\ref{PT1}) give the zeroth- and first-order FCI coefficients:
\begin{equation}
\label{CPT}
C_n^{(0)} = \begin{cases}
c_n, & n \leq \scr{N}\\
0,   & n > \scr{N}\\
\end{cases},
~
\D C_n = \begin{cases}
0, & n \leq \scr{N}\\
\frac{\mel{n}{\Ham}{\Psi\SCI}}{E\SCI - H_{nn}}, & n > \scr{N}\\
\end{cases}.
\end{equation}
The first-order correction is entirely perturbative.

Consider an $N$-electron wavefunction in the Slater basis
\begin{equation}
\label{D5}
\ket{\Phi} = \sum_{n = 1}^{N\Det}B_n\ket{n}.
\end{equation}
Its second-quantized \cite{SO96} density is
\begin{equation}
\label{D1}
\r(\br) = \sum_{nm = 1}^{K}\sum_{AB = \a\b} \g_{nmAB} \phi_n(\br)\phi_m(\br).
\end{equation}
Uppercase letters index spins and lowercase letters index the $K$ real orthonormal spatial orbitals, $\phi_n(\br)$. The spin density matrix is
\begin{equation}
\label{D4}
\g_{nmAB} = \mel{\Phi}{a_{nA}^\dag a_{mB}}{\Phi}.
\end{equation}
All determinants in Eq. (\ref{D5}) have fixed $N_\a$ and $N_\b$, so
\begin{equation}
\label{D2}
\g_{nm\a\b} = \g_{nm\b\a} = 0.
\end{equation}
We consider only closed shells (spin singlets with a doubly occupied HF reference), so
\begin{equation}
\label{D3}
\g_{nm\a\a} = \g_{nm\b\b}.
\end{equation}
We plug Eqs. (\ref{D4}), (\ref{D2}), and (\ref{D3}) into Eq. (\ref{D1}):
\begin{equation}
\r(\br) = 2\sum_{nm = 1}^{K}\mel{\Phi}{a_{n\a}^\dag a_{m\a}}{\Phi} \phi_n(\br)\phi_m(\br).
\end{equation}
Substituting Eq. (\ref{D5}) and defining $a_{n\a}^\dag a_{m\a}\ket{i}=\ket{i_m^n}$ yields
\begin{equation}
\r(\br) = 2\sum_{nm = 1}^{K}\sum_{ij= 1}^{N\Det}B_iB_j\bra{i}\ket{j_m^n} \phi_n(\br)\phi_m(\br).
\end{equation}
Collecting terms common to all wavefunctions
\begin{equation}
\label{Mij}
\scr{M}_{ij} = 2\sum_{nm = 1}^{K}\bra{i}\ket{j_m^n} \phi_n(\br)\phi_m(\br),
\end{equation}
yields
\begin{equation}
\r(\br) = \sum_{ij= 1}^{N\Det}\scr{M}_{ij}B_iB_j.
\end{equation}
Substituting $\ket{\Psi\FCI}$ and $\ket{\Psi\SCI}$ for $\ket{\Phi}$ yields
\begin{equation}
\label{D6}
\r\FCI(\br) = \sum_{ij= 1}^{N\Det}\scr{M}_{ij}C_iC_j, ~ \r\SCI(\br) = \sum_{ij= 1}^{\scr{N}}\scr{M}_{ij}c_ic_j.
\end{equation}

The SCI error is $\D(\br) = \r\SCI(\br) - \r\FCI(\br)$. Using Eq. (\ref{D6}) and $\scr{M}_{nm} = \scr{M}_{mn}$ (proving this symmetry is straightforward) yields
\begin{multline}
\label{ExErr}
\D = \sum_{nm= 1}^{\scr{N}}\scr{M}_{nm}(c_n c_m - C_n C_m) - \sum_{nm = \scr{N} + 1}^{N\Det}\scr{M}_{nm}C_n C_m\\
- 2\sum_{n = 1}^{\scr{N}}\sum_{m = \scr{N} + 1}^{N\Det}\scr{M}_{nm}C_n C_m.
\end{multline}

We simplify the exact SCI error by assuming localized orbitals:
\begin{equation}
1 \gg \int d\br\,|\phi_n(\br)\phi_m(\br)|, \qquad n \neq m.
\end{equation}
Since we seek the integrated $L_1$ error, we neglect $\phi_n\phi_m$ cross terms in Eq. (\ref{ExErr}). This approximation should be least accurate for atoms, yet works well even there (Sec. \ref{sec:L1PT} and Appendix \ref{sec:Fig}). Our calculations use natural orbitals, which may be more localized than canonical HF orbitals. Applying this approximation to Eq. (\ref{Mij}) yields
\begin{multline}
\scr{M}_{ij} \sim 2\sum_{n = 1}^{K}\bra{i}\ket{j_n^n} \phi_n(\br)^2 =\\
2\sum_{n \in \ket{j}}\bra{i}\ket{j_n^n} \phi_n(\br)^2 + 2\sum_{n \notin \ket{j}}\bra{i}\ket{j_n^n} \phi_n(\br)^2,
\end{multline}
where $n\in\ket{j}$ and $n\notin\ket{j}$ denote orbitals of $\ket{j}$ occupied and unoccupied by an $\a$ electron, respectively.  For unoccupied orbitals, $\bra{i}\ket{j_n^n}=0$. For occupied orbitals, $\ket{j_n^n}=\ket{j}$, so $\bra{i}\ket{j_n^n}=\d_{ij}$. Therefore
\begin{equation}
\scr{M}_{ij} \sim 2\d_{ij}\sum_{n \in \ket{j}} \phi_n(\br)^2 = 2\d_{ij}\r^\a_j(\br),
\end{equation}
where $\r^\a_j(\br)$ is the $\a$ spin density of determinant $\ket{j}$ ($\r = \r^\a + \r^\b$).  Plugging into Eq. (\ref{ExErr}) yields
\begin{equation}
\D(\br) \sim 2\sum_{n = 1}^{\scr{N}}(c_n^2 - C_n^2)\r^\a_n(\br) - 2\sum_{n = \scr{N} + 1}^{N\Det}C_n^2\r^\a_n(\br).
\end{equation}
The error has two sources: incorrect variational coefficients and neglected perturbative determinants. To determine which dominates, we expand the FCI coefficients to first order using Eq. (\ref{CPT}):
\begin{equation}
\D(\br) \sim  - 2\sum_{n = \scr{N} + 1}^{N\Det} \D C_n^2\,\r^\a_n(\br).
\end{equation}
The dominant error is perturbative.

The $L_1$ error is $L_1 = \int d\br\,|\D(\br)|$. Since $\rho^\a_n(\br)\geq0$, $\int d\br\,\rho_n^\a(\br)=N_\a$, and $N = 2N_\a$ for closed shells,
\begin{equation}
\label{L1IOrd}
L_1 \sim N \sum_{n = \scr{N} + 1}^{N\Det} \D C_n^2 = N \sum_{n = \scr{N} + 1}^{N\Det} \left(\frac{\mel{n}{\Ham}{\Psi\SCI}}{E\SCI - H_{nn}}\right)^2.
\end{equation}
Restoring the notation of the main text, we recover Eq. (\ref{L1PT}). The closed-shell assumption merely simplifies the algebra. The two nontrivial assumptions are orbital localization and that $\Om$ is sufficiently close to 1 for ENPT to work.